\documentclass[10pt,a4letter]{article}
\usepackage[english]{babel}
\usepackage{comment}

\usepackage{amsmath}
\usepackage{amssymb}
\usepackage{dsfont}
\usepackage{graphicx,epsfig}
\usepackage{slashed}
\usepackage[mathscr]{eucal}
\usepackage{placeins}

\usepackage{color}
\numberwithin{equation}{section}

\usepackage[numbers,sort&compress]{natbib}
\usepackage{multirow}
\usepackage{tabularray}
\usepackage{tabularx}
\UseTblrLibrary{booktabs}
\usepackage{float}

\usepackage{slashed}
\usepackage{braket}

\usepackage{scalefnt,pstricks}
\usepackage[normalem]{ulem}

\usepackage{xspace}
\usepackage{setspace}
\usepackage{xstring}
\usepackage{mathrsfs}
\usepackage{amsbsy}
\usepackage{makecell}

\usepackage{lipsum}
\usepackage[colorlinks=true
,urlcolor=blue
,anchorcolor=blue
,citecolor=blue
,filecolor=blue
,linkcolor=blue
,menucolor=blue
,pagecolor=blue
,linktocpage=true
,pdfproducer=medialab
,pdfa=true
]{hyperref}
\usepackage[capitalise]{cleveref}
\usepackage{shuffle}
\usepackage{subfig}
\usepackage{tikz}
\usetikzlibrary{decorations.pathmorphing}
\tikzset{
	massless/.style={line width=0.7pt},
	massive/.style={line width=2pt,red!70!black},
	gluon/.style={decorate,decoration={coil,aspect=0.6,amplitude=1.6pt,segment length=3pt},line width=0.5pt},
	top/.style={line width=2pt,red!70!black},
	higgs/.style={dashed,line width=0.9pt},
	proplabel/.style={font=\scriptsize,inner sep=1pt},
}

\newcommand{\eps}{\epsilon}

\newcommand{\ii}{\mathrm{i}}

\newcommand{\ep}[2]{\varepsilon_{#1}\!\cdot p_{#2}}
\newcommand{\gA}{\big[(\ep13) (\ep24)-(\ep14) (\ep23)\big]}
\newcommand{\gS}{\big[(\ep13) (\ep24)+(\ep14) (\ep23)\big]}

\def\ttH{\ensuremath{t \bar t H}\xspace}
\def\ttj{\ensuremath{t \bar t j}\xspace}
\def\ttW{\ensuremath{t \bar t W}\xspace}

\begin{document}
\begin{titlepage}
\begin{flushright}
TIF-UNIMI-2026-23
\end{flushright}

\vspace*{0.5cm}

\begin{center}
  {\Large \bf A first look at the two-loop QCD amplitudes for $t\bar{t}H$ production in the gluon channel}
\end{center}

\par \vspace{2mm}
\begin{center}
{\bf Alessandro Porcari${}^{(a)}$}, {\bf Matteo~Becchetti${}^{(a)}$}, {\bf Tiziano~Peraro${}^{(a)}$} and {\bf Simone~Zoia${}^{(b)}$}
\vspace{5mm}\\
${}^{(a)}$ Dipartimento di Fisica e Astronomia, Universit\`{a} di Bologna and\\ INFN, Sezione di Bologna, via Irnerio 46, 40126 Bologna, Italy\\[0.25cm]
${}^{(b)}$ INFN, Sezione di Milano, via Celoria 16, 20133 Milano, Italy\\[0.25cm]
\end{center}

\par \vspace{2mm}
\begin{center} {\large \bf Abstract}

\end{center}
\begin{quote}
\pretolerance 10000

We present a first evaluation of the two-loop QCD amplitudes for the production of a top--antitop pair in association with a Higgs boson in the gluon channel.
We work in the leading-colour approximation and retain the exact dependence on the top-quark and Higgs-boson masses.
We decompose the amplitudes into colour-stripped form factors, which we express in terms of scalar loop integrals and evaluate numerically with high precision in the physical region using the auxiliary-mass-flow method.
We validate our results through the cancellation of infrared and ultraviolet poles, gauge invariance, Bose symmetry and a comparison with known results at one loop.
We provide benchmark values for the finite remainders and the hard functions at several phase-space points, as well as expressions for the form factors in terms of scalar loop integrals.

\end{quote}

\vspace*{\fill}
December 2026
\end{titlepage}

\tableofcontents

\section{Introduction}
\label{sec:introduction}

The high centre-of-mass energy of the LHC makes the production of high-multiplicity final states common, and such processes are therefore the subject of intensive experimental and theoretical study.
Among them, the production of a top--antitop pair in association with a Higgs boson (\ttH) stands out, since it provides the most direct probe of the top-quark Yukawa coupling.
A precise determination of this coupling is essential to test the Standard Model (SM) and, possibly, to uncover signs of new physics.
After the first observation of \ttH production by ATLAS~\cite{ATLAS:2018mme} and CMS~\cite{CMS:2018uxb} in 2018, the experimental uncertainty is projected to reach approximately 2\% in the upcoming high-luminosity phase of the LHC~\cite{Cepeda:2019klc}, calling for a comparable improvement in the theoretical predictions.

Owing to its importance, \ttH production has a long history of theoretical studies.
Leading-order (LO) QCD predictions were first presented in Refs.~\cite{Ng:1983jm,Kunszt:1984ri}.
Next-to-leading-order (NLO) QCD corrections were then computed for on-shell top quarks~\cite{Beenakker:2001rj,Beenakker:2002nc,Reina:2001bc,Reina:2001sf,Dawson:2002tg,Dawson:2003zu}, and later complemented by NLO electroweak (EW) corrections~\cite{Frixione:2014qaa,Zhang:2014gcy,Frixione:2015zaa}.
Off-shell computations including the top-quark decays are also available, at NLO QCD~\cite{Denner:2015yca,Stremmer:2021bnk} and at NLO EW~\cite{Denner:2016wet}.
Beyond fixed order, several analyses have focused on soft-gluon resummation~\cite{Kulesza:2015vda,Broggio:2015lya,Broggio:2016lfj,Kulesza:2017ukk,Broggio:2019ewu,Ju:2019lwp,Kulesza:2020nfh}.
The current state of the art is represented by approximate NNLO QCD predictions combined with soft-gluon resummation and EW corrections~\cite{Balsach:2025jcw}.
The underlying approximate NNLO QCD corrections were first computed in Refs.~\cite{Catani:2022mfv,Devoto:2024nhl}, where the two-loop amplitudes were approximated either in the soft-Higgs limit or in the high-energy regime, and they have recently been matched to parton showers~\cite{Biello:2026nhj}.

In typical \ttH events, however, the masses of the top quark and the Higgs boson are comparable to the kinematic invariants, so the approximations must be extrapolated outside their nominal region of validity.
While the resulting uncertainty has been estimated to be smaller than the remaining perturbative uncertainties~\cite{Catani:2022mfv,Devoto:2024nhl,Biello:2026nhj}, a computation of the two-loop amplitudes with exact kinematics is needed both to remove it and to assess the reliability of the approximations.
Several steps towards this goal have been taken in recent years.
The one-loop amplitudes for $gg \to \ttH$ were computed in Ref.~\cite{Buccioni:2023okz}, including terms up to $\mathcal{O}(\eps^2)$ in the dimensional regulator $\eps$.
At two loops, the first numerical results were obtained in Ref.~\cite{Agarwal:2024jyq} for the contributions with closed quark loops in the quark-initiated channel, and the master integrals for the leading-colour contributions with a closed light-quark loop were computed in Refs.~\cite{FebresCordero:2023pww,Devoto:2026rkh}.
Finally, a first computation of the leading-colour two-loop amplitude in the $q\bar{q} \to \ttH$ channel was presented in Ref.~\cite{Chen:2026bxb}, where its impact on the total cross section was found to agree with the previous approximation within the respective uncertainties.

Computing the two-loop amplitudes for this process with exact dependence on the kinematic invariants and on the masses of the top quark and the Higgs boson runs into the usual conundrum of high-multiplicity calculations, made considerably harder by massive particles in both the external states and the internal propagators.
First, the amplitudes depend on many variables (seven for \ttH), so that the expressions in intermediate steps and in the final result become very large, making symbolic manipulations costly and placing severe demands on the efficiency of the numerical evaluation.
Second, the Feynman integrals involve higher-genus geometries such as elliptic curves, which, together with the algebraic complexity, make it very challenging to use the special-function techniques that have been central to bringing massless $2 \to 3$ amplitudes to phenomenology.
As a result, only a few two-loop $2 \to 3$ amplitudes with massive external and internal particles are available: besides Refs.~\cite{Agarwal:2024jyq,Chen:2026bxb} mentioned above, the leading-colour QCD amplitudes for top-quark pair production in association with a jet (\ttj)~\cite{Badger:2025ljy,Badger:2025ilt} and with a $W$ boson (\ttW)~\cite{Becchetti:2026awn,Becchetti:2026yxl}.
For \ttj, an analytic representation was obtained by combining state-of-the-art amplitude methods with new developments in expressing master integrals in terms of special functions~\cite{Badger:2024dxo}.
For \ttW, with just one more variable, the complexity increased to the point that a hybrid approach was needed, in which the two-loop amplitudes are evaluated numerically without a fully analytic representation.

In this paper, we present a first evaluation of the two-loop QCD amplitudes for \ttH production in the gluon channel with no kinematic approximations.
Our goal is to provide benchmark results for this calculation, together with information on its structure that can guide future work.
Compared to the quark-initiated channel~\cite{Chen:2026bxb}, the gluon channel is considerably more involved: it receives contributions from more Feynman diagrams and integral families, its leading-colour amplitude has two independent colour structures and sixteen tensor structures rather than one and eight, respectively, and the three-gluon vertices lead to integrands of higher rank.
At the same time, the gluon channel dominates \ttH production at the LHC, so its two-loop amplitudes are essential for NNLO predictions.
We work in the \textit{leading-colour approximation} (LCA), i.e.\ we retain only the terms that are leading in the limit $N_c, n_l \to \infty$ with $n_l/N_c$ fixed, where $N_c$ and $n_l$ are the numbers of colours and of light-quark flavours, respectively.
We generate the amplitude from Feynman diagrams and decompose it into colour-stripped form factors, which we express in terms of scalar loop integrals of twenty integral families with up to four massive propagators.
Several of their sectors have maximal cuts involving elliptic curves, as in the \ttj and \ttW cases.
We evaluate the scalar integrals numerically with \textsc{AMFlow}~\cite{Liu:2022chg,Liu:2017jxz,Huang:2026rjb} and provide benchmark values for the finite remainders and the hard functions at several points in the physical region.
In the ancillary files~\cite{zenodo}, we provide these values together with the form factors in terms of scalar integrals, from which they can be reproduced.

The paper is structured as follows.
In~\cref{sec:setup}, we define the process and its kinematics, introduce the colour and tensor decomposition of the amplitude, and discuss the renormalisation of the ultraviolet poles and the structure of the infrared singularities.
In~\cref{sec:computation}, we describe the generation of the amplitude, classify the integral families and their master integrals, and present the numerical evaluation of the integrals with \textsc{AMFlow}.
In~\cref{sec:checks}, we describe the checks we performed to validate our results, and in~\cref{sec:results} we define the hard functions and present numerical values at benchmark points in the physical region.
We draw our conclusions in~\cref{sec:conclusions}, and collect further technical details in the appendices: the renormalisation constants and anomalous dimensions in Appendix~\ref{app:constants}, and the tensor basis in Appendix~\ref{app:tensor}.

\section{Computational framework}
\label{sec:setup}

In this section, we describe the framework we used to compute the two-loop finite remainder.
We work in dimensional regularisation with $d=4-2\eps$ space-time dimensions, in the 't~Hooft--Veltman (tHV) scheme~\cite{tHooft:1972tcz}: loop momenta and virtual gluon states are $d$-dimensional, while external momenta, polarisation vectors and spinors are in four dimensions.
We first define the scattering process and its kinematics in~\cref{sec:kinematics}. 
In~\cref{sec:decomposition}, we present the colour and tensor decomposition of the amplitude. 
Finally, in~\cref{sec:uvir}, we discuss the renormalisation of ultraviolet (UV) poles and the structure of infrared (IR) singularities.

\subsection{Process and kinematics}
\label{sec:kinematics}

We consider the on-shell production of a top--antitop pair in association with a Higgs boson in the gluon channel:
\begin{equation}
	g(p_1) + g(p_2) + t(p_3) + \bar t(p_4) + H(p_5) \; \to \; 0 \,.
	\label{eq:process}
\end{equation}
We take all momenta $p_i$ as incoming, so that momentum conservation and the on-shell conditions read
\begin{equation}
	\sum_{i=1}^{5} p_i = 0 \,, \qquad
	p_1^2 = p_2^2 = 0 \,, \qquad
	p_3^2 = p_4^2 = m_t^2 \,, \qquad
	p_5^2 = m_H^2 \,,
	\label{eq:onshell}
\end{equation}
where $m_t$ and $m_H$ are the masses of the top quark and the Higgs boson, respectively. 
The process in~\cref{eq:process} depends on seven independent Lorentz invariants. 
To make contact with the one-loop computation of Ref.~\cite{Buccioni:2023okz}, we choose them as
\begin{equation}
	\vec x = \left(s_{12}, s_{13}, s_{14}, s_{23}, s_{24}, s_{34}, m_t^2 \right) \,,
	\label{eq:variables}
\end{equation}
where $s_{ij} = (p_i + p_j)^2$ and the mass of the Higgs boson is fixed by momentum conservation,
\begin{equation}
	m_H^2 = s_{12} + s_{13} + s_{14} + s_{23} + s_{24} + s_{34} - 4 m_t^2 \,.
	\label{eq:mH}
\end{equation}
The invariants in \cref{eq:variables} map into each other upon exchanging the gluon momenta ($p_1 \leftrightarrow p_2$) or the top-quark momenta ($p_3 \leftrightarrow p_4$), thereby making the symmetries of the amplitude more transparent.
A further, parity-odd invariant can be built by contracting four independent momenta with the Levi-Civita symbol.
We do not include it among the variables for two reasons. 
First, the squared amplitude summed over polarisations is parity-even. 
Second, the parity-odd dependence of the amplitude is captured entirely by the tensor structures of the decomposition discussed in~\cref{sec:decomposition}: the form factors we compute are parity-even scalar quantities.

The physical region for $t\bar{t}H$ production is the $s_{12}$ channel,
\begin{equation}
	g(p_1) + g(p_2) \; \to \; \bar t(-p_3) + t(-p_4) + H(-p_5) \,,
	\label{eq:physical}
\end{equation}
which is obtained from~\cref{eq:process} by crossing. 
With the mostly-minus metric, this region is defined by the following constraints on the scalar products,
\begin{equation}
	\begin{gathered}
		p_1 \cdot p_2 > 0 \,, \qquad
		p_1 \cdot p_3 < 0 \,, \qquad
		p_1 \cdot p_4 < 0 \,, \qquad
		p_1 \cdot p_5 < 0 \,, \qquad
		p_2 \cdot p_3 < 0 \,, \\
		p_2 \cdot p_4 < 0 \,, \qquad
		p_2 \cdot p_5 < 0 \,, \qquad
		p_3 \cdot p_4 > 0 \,, \qquad
		p_3 \cdot p_5 > 0 \,, \qquad
		p_4 \cdot p_5 > 0 \,,
	\end{gathered}
	\label{eq:physregion1}
\end{equation}
and on the Gram determinants,
\begin{equation}
	G(p_i, p_j) <0 \,, \qquad
	G(p_i, p_j, p_k) > 0 \,, \qquad
	G(p_1, p_2, p_3, p_4) < 0 \,,
	\label{eq:physregion2}
\end{equation}
for all distinct $i, j, k \in \{1, \dots, 5\}$.
The Gram determinant is defined as
\begin{equation}
	G(q_1,\dots,q_n)=\det\left(2\,q_i\cdot q_j\right)_{i,j=1,\dots,n}\,.
	\label{eq:gram}
\end{equation}

\subsection{Colour and tensor decomposition}
\label{sec:decomposition}

In this subsection, we separate the dependence of the amplitude for the process in~\cref{eq:process} on the colour and polarisation of the external particles from scalar form factors, which depend only on the kinematic invariants~$\vec x$ and the dimensional regulator $\eps$.
To this end, we first decompose the amplitude in a basis of colour structures, and then express each partial amplitude as a linear combination of tensor structures multiplied by scalar form factors.
The perturbative expansion of the bare amplitude $\mathcal{A}$ is given by
\begin{align}
\mathcal{A} = 4 \pi \alpha_s^{\rm b} y_t^{\rm b} \sum_{\ell \geq 0} \left( \frac{S_\eps \alpha_s^{\rm b}}{4\pi}\right)^{\!\ell} \mathcal{A}^{(\ell)} \,, 
\end{align}
with $S_\eps = (4 \pi)^{\eps} e^{-\eps \gamma_E}$ and $\alpha_s^{\rm b} = (g_s^{\rm b})^2 / (4 \pi)$.
We denote by $g_s^{\rm b}$ the bare strong coupling and by $y_t^{\rm b} = m_t^{\rm b}/v$ the bare top Yukawa coupling, where $m_t^{\rm b}$ is the bare top-quark mass and $v$ the vacuum expectation value of the Higgs field.

Denoting by $a_1$ ($a_2$) the adjoint colour index of the gluon carrying momentum $p_1$ ($p_2$) and by $i_3$ ($i_4$) the fundamental (anti-fundamental) index of the top (antitop) quark, the colour space of the amplitude is spanned by the basis
\begin{equation}
	\mathcal{C}_1 = \left( T^{a_1} T^{a_2} \right)_{i_4 i_3} \,, \qquad
	\mathcal{C}_2 = \left( T^{a_2} T^{a_1} \right)_{i_4 i_3} \,, \qquad
	\mathcal{C}_3 = \delta^{a_1 a_2} \delta_{i_4 i_3} \,,
	\label{eq:colourbasis}
\end{equation}
where $T^a$ are the generators of $SU(N_c)$ in the fundamental representation, normalised such that $\mathrm{Tr}(T^a T^b) = T_F \delta^{ab}$ with $T_F = 1/2$. 
We then decompose the bare $\ell$-loop amplitude in the colour basis of \cref{eq:colourbasis}, 
\begin{equation}
	\mathcal{A}^{(\ell)} = \sum_{k = 1}^{3} \mathcal{C}_k \, \mathcal{A}_k^{(\ell)} \,.
	\label{eq:expansion}
\end{equation}
The $\ell$-loop partial amplitudes $\mathcal{A}_k^{(\ell)}$ depend on the number of colours, $N_c=3$, and on the number of light-quark flavours, $n_l=5$.
We adopt the LCA, i.e.\ we retain only the terms of the amplitude that are leading in the limit $N_c, n_l \to \infty$ with $n_l/N_c$ held fixed.
In particular, contributions from closed top-quark loops are subleading and are neglected.
The LCA significantly simplifies the calculation, as only planar Feynman diagrams contribute and the colour structure $\mathcal{C}_3$ drops out.  We observe that the subleading-colour contributions to the squared amplitude that are suppressed by $1/N_c$ all contain top-quark loops. 
The other contributions neglected in the LCA are suppressed by $1/N_c^2$.
Their phenomenological impact is expected to be small compared to the remaining theoretical uncertainties in the bulk of the phase space, although they might become relevant in some kinematic regions.
Up to two loops, the leading-colour partial amplitudes $\mathcal{A}_k^{(\ell)}$ (with $k=1,2$) are expanded in powers of $N_c$ and $n_l$ as
\begin{equation}
	\begin{aligned}
		\mathcal{A}_k^{(0)} & = A_{k}^{(0)} \,, \\
		\mathcal{A}_k^{(1)} & = N_c \, A_{k, N_c}^{(1)} + n_l \, A_{k, n_l}^{(1)} \,, \\
		\mathcal{A}_k^{(2)} & = N_c^2 \, A_{k, N_c^2}^{(2)} + N_c \, n_l \, A_{k, N_c n_l}^{(2)} + n_l^2 \, A_{k, n_l^2}^{(2)} \,.
	\end{aligned}
	\label{eq:LCexpansion}
\end{equation}
For brevity, we omit the colour indices in what follows whenever no confusion can arise.

We expand each partial amplitude $\mathcal{A}^{(\ell)}$ in a basis of tensor structures $T_i$ built from the external momenta, polarisation vectors and spinors,
\begin{equation}
	\mathcal{A}^{(\ell)} = \sum_{i = 1}^{N} F_i^{(\ell)} T_i \,.
	\label{eq:tensordec}
\end{equation}
The form factors $F_i^{(\ell)}$ are scalar functions of the kinematic invariants $\vec{x}$ and $\eps$.
We use the basis of Ref.~\cite{Buccioni:2023okz}, constructed following the method of physical projectors~\cite{Peraro:2019cjj,Peraro:2020sfm} to benefit from the simplification associated with the four-dimensional external states in the tHV scheme. 
In particular, such a basis is the same at every loop order, and the number of tensors, $N$ in \cref{eq:tensordec}, equals the number of independent helicity configurations.
Each gluon has two polarisations and each (anti)top quark has two spin configurations, so $N = 2^2 \times 2^2 = 16$.
Besides transversality, $\varepsilon_i \cdot p_i = 0$, we impose the following gauge-fixing conditions on the gluon polarisation vectors,
\begin{equation}
	\varepsilon_1 \cdot p_2 = \varepsilon_2 \cdot p_1 = 0 \,.
	\label{eq:gauge}
\end{equation}
The tensors then take the general form
\begin{equation}
\bar{v}(p_4) \mathcal{V}_a u(p_3) \; (\varepsilon_1 \cdot p_b) \; (\varepsilon_2 \cdot p_c) \,, \qquad b, c \in \{3, 4\} \,,
\end{equation}
where $\bar{v}(p_4)$ and $u(p_3)$ are the antitop and top spinors, and $\mathcal{V}_a$ is a linear combination of the independent Dirac structures
\begin{equation}
\left\{\mathbb{I}, \slashed{p}_1, \slashed{p}_2, \slashed{p}_1 \slashed{p}_2 \right\}.
\end{equation}
The tensors $T_i$ with $i \in \{1,2,5,6,7,8,9,10\}$ are symmetric under the exchange of the two gluons, $(p_1, \varepsilon_1) \leftrightarrow (p_2, \varepsilon_2)$, and the remaining eight are anti-symmetric.
We refer to Ref.~\cite{Buccioni:2023okz} for the derivation and list the tensors explicitly in Appendix~\ref{app:tensor}.

The form factors $F_i^{(\ell)}$ are obtained from the $\ell$-loop partial amplitude through projectors $P_i$ satisfying $\sum_{\rm pol} P_i T_j = \delta_{ij}$, where we sum over all external polarisations and spins.
The projectors are given by 
\begin{equation}
	P_i = \sum_{j = 1}^{16} \left(M^{-1} \right)_{ij} T_j^\dagger\,,
	\label{eq:projectors}
\end{equation}
where
\begin{equation}
	M_{ij} = \sum_{\mathrm{pol}} T_i^\dagger T_j \,, \qquad i, j \in \{ 1, \dots, 16 \} \,.
	\label{eq:Mmatrix}
\end{equation}
For the gauge choice of \cref{eq:gauge}, the polarisation sums of the gluons read
\begin{equation}
	\sum_{\mathrm{pol}} \varepsilon_1^\mu \varepsilon_1^{\nu*} = \sum_{\mathrm{pol}} \varepsilon_2^\mu \varepsilon_2^{\nu*} = - g^{\mu\nu} + \frac{p_1^\mu p_2^\nu + p_2^\mu p_1^\nu}{p_1 \cdot p_2}\,.
	\label{eq:polsum}
\end{equation}
Since the polarisation vectors enter the tensors only through their contractions with external momenta, the metric tensor in \cref{eq:polsum} is always contracted with a four-dimensional external momentum, so that $M$ is independent of $d$. 
Moreover, $M$ is block diagonal: the tensors $T_1, \dots, T_4$, which contain the antisymmetric combination $(\ep13)(\ep24)-(\ep14)(\ep23)$ of the polarisation vectors, are orthogonal to $T_5, \ldots, T_{16}$. 
In practice, we first compute \textit{amplitude projections} $B_i^{(\ell)}$, obtained by projecting the amplitude onto the conjugate tensors,
\begin{equation}
	B_i^{(\ell)} = \sum_{\mathrm{pol}} T_i^\dagger \mathcal{A}^{(\ell)}\,.
	\label{eq:preformfactors}
\end{equation}
The integrands of these amplitude projections are in fact algebraically simpler to compute than those of the form factors.
Finally, the form factors are obtained from the amplitude projections as
\begin{equation}
	F_i^{(\ell)} = \sum_{j = 1}^{16} \left(M^{-1} \right)_{ij} B_j^{(\ell)}\,.
	\label{eq:formfactors}
\end{equation}

\subsection{Ultraviolet and infrared poles}
\label{sec:uvir}

In this subsection, we discuss the subtraction of the UV and IR poles in~$\eps$ from the bare amplitude. 
We begin with UV renormalisation.
We renormalise the strong coupling $\alpha_s^{\rm b}$ in the $\overline{\mathrm{MS}}$ scheme with $n_l$ light flavours, and the top-quark mass $m_t^{\rm b}$, the top-quark field $\psi_t^{\rm b}$ and the top-quark Yukawa coupling $y_t^{\rm b}$ in the on-shell scheme.
This amounts to replacing the bare quantities with the renormalised ones~---~$\alpha_s$, $m_t$, $\psi_t$ and $y_t$~---~multiplied by renormalisation factors $Z_X$, as
\begin{equation}
	S_\eps \alpha_s^{\rm b} = \mu^{2\eps} Z_{\alpha_s} \alpha_s(\mu) \,, \qquad
	m_t^{\rm b} = Z_m m_t \,, \qquad
	\psi_t^{\rm b} = Z_t^{1/2} \, \psi_t \,, \qquad
	y_t^{\rm b} = Z_m y_t \,,
	\label{eq:renormalisation}
\end{equation}
where $\mu$ is the renormalisation scale.
The renormalisation of the top-quark Yukawa coupling follows from that of the top-quark mass, since $y_t = m_t/v$. 
In the on-shell scheme, the wave-function renormalisation of the gluons receives contributions only from closed top-quark loops~\cite{Czakon:2007wk}.
Since these are neglected in the LCA, we do not need to renormalise the gluon wave function.
The renormalisation constants $Z_X$ are expanded in the renormalised strong coupling as
\begin{equation}
	Z_X = 1 + \sum_{\ell \geq 1} \left(\frac{\alpha_s(\mu)}{4 \pi} \right)^{\!\ell} \delta Z_X^{(\ell)} \,, \qquad X \in \{\alpha_s, m, t\} \,.
	\label{eq:Zexpansion}
\end{equation}
The expressions up to two loops are listed in Appendix~\ref{app:constants}. 
The renormalised amplitude is then defined from the bare one as
\begin{align}
	\mathcal{A}_\mathrm{ren} = Z_t \, \mathcal{A} \Bigl( \alpha_s^{\rm b} = \mu^{2 \eps} S_{\eps}^{-1} Z_{\alpha_s} \alpha_s , \, m_t^{\rm b}=Z_m m_t, \, y_t^{\rm b} = Z_m y_t \Bigr) \,.
\end{align}
In practice, we renormalise the top-quark mass through mass counterterms.
We replace $m_t^{\rm b}$ with $Z_m m_t$ in all top-quark propagators of the bare amplitude and expand them as
\begin{equation}
	\frac{\ii}{\slashed{p} - m_t^{\rm b}} = \frac{\ii}{\slashed{p} - m_t} \sum_{n \geq 0} \left[\frac{(Z_m - 1) \, m_t}{\slashed{p} - m_t}\right]^n \,.
	\label{eq:propren}
\end{equation}
Inserted into the $\ell$-loop amplitude, this expansion yields
\begin{align}
	\mathcal{A}^{(\ell)}(m_t^{\rm b}) = \mathcal{A}^{(\ell)}(m_t^{\rm b}=m_t) + \mathcal{A}^{(\ell)}_{\mathrm{mct}}(m_t) \,,
\end{align}
where $\mathcal{A}^{(\ell)}_{\mathrm{mct}}$ has a Taylor expansion around $Z_m = 1$ of the form
\begin{equation}
	\mathcal{A}^{(\ell)}_{\mathrm{mct}} = \sum_{n \geq 1} \left(Z_m - 1\right)^n \mathcal{A}^{(\ell)}_{\mathrm{mct}, n} \,.
	\label{eq:mctexpansion}
\end{equation}
Since $Z_m - 1$ is of order $\alpha_s$, $\mathcal{A}^{(\ell)}_{\mathrm{mct}}$ only contributes to the renormalisation of higher-loop amplitudes.
We expand the renormalised amplitude $\mathcal{A}_\mathrm{ren}$ in the renormalised strong coupling as
\begin{align}
	\mathcal{A}_{\mathrm{ren}} = 4 \pi \alpha_s \, y_t \, \frac{\mu^{2\eps}}{S_{\eps}} \sum_{\ell \geq 0} \left(\frac{\alpha_s}{4 \pi} \right)^{\!\ell} \mathcal{A}_{\mathrm{ren}}^{(\ell)} \,.
	\label{eq:Areny}
\end{align}
Up to two loops, we have
\begin{align}
\label{eq:Aren}
\begin{aligned}
	\mathcal{A}^{(0)}_\mathrm{ren} & = \mathcal{A}^{(0)} \,, \\
	\mathcal{A}^{(1)}_\mathrm{ren} & = \mu^{2 \eps} \mathcal{A}^{(1)} + \left(\delta Z_{\alpha_s}^{(1)} + \delta Z_t^{(1)} + \delta Z_m^{(1)} \right) \mathcal{A}^{(0)} + \delta Z_m^{(1)} \mathcal{A}^{(0)}_{\mathrm{mct}, 1} \,, \\
	\mathcal{A}^{(2)}_\mathrm{ren} & = \mu^{4 \eps} \mathcal{A}^{(2)} + \mu^{2\eps} \left[\left(2 \, \delta Z_{\alpha_s}^{(1)} + \delta Z_t^{(1)} + \delta Z_m^{(1)} \right) \mathcal{A}^{(1)} + \delta Z_m^{(1)} \mathcal{A}^{(1)}_{\mathrm{mct}, 1} \right]  \\
	& \quad + \Big(\delta Z_{\alpha_s}^{(2)} + \delta Z_t^{(2)} + \delta Z_m^{(2)} + \delta Z_{\alpha_s}^{(1)} \delta Z_t^{(1)} + \delta Z_{\alpha_s}^{(1)} \delta Z_m^{(1)} + \delta Z_t^{(1)} \delta Z_m^{(1)} \Big) \mathcal{A}^{(0)}  \\
	& \quad + \Big[\delta Z_m^{(2)} + \delta Z_m^{(1)} \left(\delta Z_{\alpha_s}^{(1)} + \delta Z_t^{(1)} + \delta Z_m^{(1)} \right) \Big] \mathcal{A}^{(0)}_{\mathrm{mct}, 1} + \left(\delta Z_m^{(1)} \right)^2 \mathcal{A}^{(0)}_{\mathrm{mct}, 2} \,.
\end{aligned}
\end{align}
We decompose the amplitudes with counterterm insertions $\mathcal{A}^{(\ell)}_{\mathrm{mct}, n}$ and the renormalised amplitudes $\mathcal{A}^{(\ell)}_\mathrm{ren}$ in the same colour and Dirac bases discussed above. 
Since the renormalisation constants are scalar quantities, Eqs.~\eqref{eq:Aren} hold separately for each form factor and amplitude projection.

The renormalised amplitudes contain poles of IR origin. 
We remove them following Refs.~\cite{Becher:2009cu,Becher:2009qa,Becher:2009kw,Ferroglia:2009ep,Ferroglia:2009ii}, and define the finite remainder $\mathcal{F}$ through
\begin{equation}
	\mathcal{A}_\mathrm{ren} = \mathbf{Z}(\eps, \{p\}, \mu) \, \mathcal{F} \,,
	\label{eq:Zdef}
\end{equation}
where $\mathbf{Z}$ is an operator in colour space and $\mathcal{F}$ is finite for $\eps \to 0$. 
By expanding $\mathbf{Z}$ as
\begin{equation}
	\mathbf{Z} = 1 + \sum_{\ell \geq 1}\left(\frac{\alpha_s}{4 \pi} \right)^{\!\ell} \mathbf{Z}^{(\ell)}
	\label{eq:Zexp}
\end{equation}
and the finite remainder analogously to~\cref{eq:Areny},
\begin{equation}
	\mathcal{F} = 4 \pi \alpha_s \, y_t \, \frac{\mu^{2\eps}}{S_{\eps}} \sum_{\ell \geq 0} \left(\frac{\alpha_s}{4 \pi} \right)^{\!\ell} \mathcal{F}^{(\ell)} \,,
	\label{eq:Fexpansion}
\end{equation}
we obtain
\begin{align}
\label{eq:finiteremainders}
\begin{aligned}
	\mathcal{F}^{(0)} & =\mathcal{A}^{(0)} \,, \\
	\mathcal{F}^{(1)} & = \mathcal{A}^{(1)}_\mathrm{ren} - \mathbf{Z}^{(1)} \mathcal{A}^{(0)} \,, \\
	\mathcal{F}^{(2)} & = \mathcal{A}^{(2)}_\mathrm{ren} - \mathbf{Z}^{(1)} \mathcal{A}^{(1)}_\mathrm{ren} - \left[\mathbf{Z}^{(2)} - \left(\mathbf{Z}^{(1)} \right)^2 \right] \mathcal{A}^{(0)} \,. 
\end{aligned}
\end{align}
The coefficients of $\mathbf{Z}$ are determined by the anomalous dimension $\mathbf{\Gamma}$ as
\begin{equation}
	\begin{aligned}
		\mathbf{Z}^{(1)} & = \frac{\Gamma'^{(1)}}{4 \eps^2} + \frac{\mathbf{\Gamma}^{(1)}}{2\eps} \,, \\
		\mathbf{Z}^{(2)} & = \frac{\left(\Gamma'^{(1)} \right)^2}{32 \eps^4} + \frac{\Gamma'^{(1)}}{8 \eps^3} \left(\mathbf{\Gamma}^{(1)} - \frac{3}{2} \beta_0 \, \textbf{1} \right) + \frac{\mathbf{\Gamma}^{(1)}}{8 \eps^2} \left(\mathbf{\Gamma}^{(1)} - 2 \beta_0 \, \textbf{1} \right) + \frac{\Gamma'^{(2)}}{16 \eps^2} + \frac{\mathbf{\Gamma}^{(2)}} {4 \eps} \,,
	\end{aligned}
	\label{eq:Zcoefficients}
\end{equation}
where $\textbf{1}$ is the identity in colour space, $\beta_0$ is the one-loop coefficient of the QCD $\beta$ function with $n_l$ flavours (see Appendix~\ref{app:constants}) and
\begin{equation}
	\mathbf{\Gamma} = \sum_{\ell \geq 1}\left(\frac{\alpha_s}{4 \pi} \right)^{\!\ell} \mathbf{\Gamma}^{(\ell)} \,, \qquad \Gamma' = \frac{\partial \mathbf{\Gamma}}{\partial \log \mu} \,.
	\label{eq:Gammaexp}
\end{equation}
For the process in \cref{eq:process}, with two massless and two massive coloured partons, the anomalous dimension reads~\cite{Becher:2009kw,Ferroglia:2009ep,Ferroglia:2009ii}
\begin{align}
	\mathbf{\Gamma} & = (\mathbf{T}_1 \cdot \mathbf{T}_2) \, \gamma_{\mathrm{cusp}}(\alpha_s) \log \left(\frac{\mu^2}{-2 p_1 \cdot p_2 - \ii 0^+}\right)  - (\mathbf{T}_3 \cdot \mathbf{T}_4) \, \gamma_{\mathrm{cusp}}(\beta_{34}, \alpha_s) + 2 \left[\gamma_g(\alpha_s) + \gamma_Q(\alpha_s)\right] \textbf{1} \notag \\
	& \phantom{=} \ + \gamma_{\mathrm{cusp}}(\alpha_s) \sum_{I = 3, 4} \sum_{j = 1, 2} (\mathbf{T}_I \cdot \mathbf{T}_j) \, \log \left( \frac{m_t \, \mu}{- 2p_I \cdot p_j - \ii 0^+} \right) + \mathbf{\Gamma}_3 + \mathcal{O}(\alpha_s^3) \,, \label{eq:Gamma} \\
	\Gamma' & = - 2 \, C_A \gamma_{\mathrm{cusp}} (\alpha_s) \, \textbf{1} \,, \label{eq:Gammaprime}
\end{align}
where $0^+$ is a positive infinitesimal quantity coming from the Feynman prescription, $\mathbf{T}_i$ is the colour generator of the $i$-th external parton, $\gamma_{\mathrm{cusp}}(\alpha_s)$ is the cusp anomalous dimension, $\gamma_g(\alpha_s)$ and $\gamma_Q(\alpha_s)$ are the anomalous dimensions of the gluon and of the heavy quark, $\gamma_{\mathrm{cusp}}(\beta_{34},\alpha_s)$ is the velocity-dependent cusp anomalous dimension, and $\mathbf{\Gamma}_3$ collects the three-parton correlations that start at two loops~\cite{Ferroglia:2009ep,Ferroglia:2009ii,Beneke:2009rj}. 
In the LCA, the colour structure $\mathcal{C}_3$ and the contributions proportional to $\mathbf{T}_3\cdot\mathbf{T}_4$ and $\mathbf{\Gamma}_3$ drop out, and $\mathbf{Z}$ becomes diagonal in the basis $\{\mathcal{C}_1,\mathcal{C}_2\}$. 
Then, for $\ell = 1,2$, the anomalous dimension coefficients $\mathbf{\Gamma}^{(\ell)}$ take the form
\begin{align}
		\mathbf{\Gamma}^{(\ell)} & = \left[2 \gamma_g^{(\ell)} + 2 \gamma_Q^{(\ell)} - \frac{N_c}{2} \gamma_{\mathrm{cusp}}^{(\ell)} \log \left(\frac{\mu^2}{-s_{12} - \ii 0^+} \right) \right] \begin{pmatrix} 1 & 0 \\ 0 & 1 \end{pmatrix} \notag \\
		& \quad - \frac{N_c}{2} \gamma_{\mathrm{cusp}}^{(\ell)} \left[\log\left( \frac{m_t \, \mu}{m_t^2-s_{14} - \ii 0^+}\right) + \log \left(\frac{m_t \, \mu}{m_t^2-s_{23} - \ii 0^+} \right)\right] \begin{pmatrix} 1 & 0 \\ 0 & 0 \end{pmatrix} \notag \\
		& \quad - \frac{N_c}{2} \gamma_{\mathrm{cusp}}^{(\ell)} \left[\log \left( \frac{m_t \, \mu}{m_t^2-s_{13} - \ii 0^+} \right) + \log \left( \frac{m_t \, \mu}{m_t^2-s_{24} - \ii 0^+} \right) \right] \begin{pmatrix} 0 & 0 \\ 0 & 1 \end{pmatrix} \,, \label{eq:GammaLC} \\
	\Gamma'^{(\ell)} & = - 2 \, N_c \gamma_{\mathrm{cusp}}^{(\ell)}  \begin{pmatrix} 1 & 0 \\ 0 & 1 \end{pmatrix}  \,, \label{eq:Gamma'LC}
\end{align}
with the coefficients of the cusp, gluon and heavy-quark anomalous dimensions given in Appendix~\ref{app:constants}. 
In the physical region for $t\bar{t} H$ production, we analytically continue 
\begin{align}
\log\left(\frac{\mu^2}{-s_{12} - \ii 0^+}\right)=\log\left(\frac{\mu^2}{s_{12}}\right)+\ii \pi \,,
\end{align}
while the arguments of the remaining logarithms in~\cref{eq:GammaLC} are positive in this region.

The finite remainders $\mathcal{F}^{(\ell)}$ defined in \cref{eq:finiteremainders} inherit from the bare amplitudes $\mathcal{A}^{(\ell)}$ the same decomposition into colour and Dirac bases discussed in \cref{sec:decomposition}, as well as the same expansion in powers of $N_c$ and $n_l$ of \cref{eq:LCexpansion}.
In particular, we expand the finite remainders in the Dirac tensors $T_i$ listed in Appendix~\ref{app:tensor},
\begin{align}
\mathcal{F}^{(\ell)} = \sum_{i=1}^{16} F_{{\rm fin}, i}^{(\ell)} \, T_i \,,
\end{align}
where the finite-remainder form factors $F_{{\rm fin}, i}^{(\ell)}$ are obtained from the finite-remainder projections,
\begin{align} 
\label{eq:Bfin}
B^{(\ell)}_{{\rm fin},i} = \sum_{\rm pol} T_i^{\dagger} \, \mathcal{F}^{(\ell)} \,,
\end{align}
through
\begin{align}
F_{{\rm fin}, i}^{(\ell)}  = \sum _{j=1}^{16} \left( M^{-1} \right)_{ij} B^{(\ell)}_{{\rm fin},j} \,,
\label{eq:formfinite}
\end{align}
with the matrix $M$ given in \cref{eq:Mmatrix}.
The relation between the finite-remainder projections $B^{(\ell)}_{{\rm fin},i}$ and the bare amplitude projections, 
including the mass-counterterm insertions,
is obtained by projecting both sides of \cref{eq:Aren,eq:finiteremainders} onto $T_i^{\dagger}$.
We omit the indices corresponding to the decomposition into the colour structures $\mathcal{C}_k$ of \cref{eq:colourbasis} and the $(N_c,n_l)$ expansion of \cref{eq:LCexpansion} for brevity.

\section{Amplitude calculation}
\label{sec:computation}

In this section, we describe the calculation of the finite remainders.
We begin in \cref{sec:integrand} with the generation of the amplitude from Feynman diagrams.
In~\cref{sec:families}, we classify the relevant families of loop integrals, and in \cref{sec:evaluation} we describe how we evaluate them numerically.
Finally, we validate our results in \cref{sec:checks} and present benchmarks in \cref{sec:results}.

\subsection{Generation of the amplitude}
\label{sec:integrand}

We compute the amplitude with a private framework written in \textsc{Form}~\cite{Vermaseren:2000nd,Ruijl:2017dtg,Davies:2026cci} and \textsc{Mathematica}. 
The Feynman diagrams are generated with the built-in diagram generator of \textsc{Form}~5~\cite{Davies:2026cci}.
Self-energy corrections on external lines are discarded since they are accounted for by the on-shell wave-function renormalisation constants.
The remaining 3634 two-loop diagrams are processed in \textsc{Form}, where we insert the Feynman rules and perform the colour algebra. 
Closed loops of light and heavy quarks are tagged by the factors $n_l$ and $n_h$, respectively.
Together with the explicit $N_c$ dependence from the colour algebra, this allows us to retain only the leading-colour terms of~\cref{eq:LCexpansion}, to which only 1215 diagrams contribute.

To organise the loop integrals, we group them into integral families, which are discussed in detail in \cref{sec:families}.
The families are constructed iteratively on the fly: the integrand of each diagram is mapped, through a shift of the loop momenta, onto an existing family or one of its subsectors, and a new family is created whenever no such mapping exists.
The shifts are determined in \textsc{Mathematica} with \textsc{FFInteRed}, a private package based on \textsc{FiniteFlow}~\cite{Peraro:2019svx}.
Finally, each family is completed with irreducible scalar products (ISPs), so that it contains eleven propagators, equal to the number of independent scalar products involving the loop momenta.

The amplitude is then multiplied by the conjugate of each Dirac tensor $T_i$ (see \cref{eq:tensors}), and the sums over polarisations and spins are performed using \cref{eq:polsum}, together with the resulting Dirac traces. The bare amplitude projections of \cref{eq:preformfactors} take the form
\begin{equation}
	B_i^{(\ell)} = \sum_{j} c_{ij}^{(\ell)}(\vec x, d) \; \mathcal{I}_j \,,
	\label{eq:Bints}
\end{equation}
where $\mathcal{I}_j$ are scalar loop integrals and the coefficients $c_{ij}^{(\ell)}$ are rational functions. 
The amplitudes with mass-counterterm insertions are generated in the same way. 
We provide the expressions of all amplitude projections as well as the matrix $M$ of \cref{eq:Mmatrix} that relates them to the form factors in our ancillary files~\cite{zenodo}.

\subsection{Integral families}
\label{sec:families}

\begin{figure}[t]
	\centering
	\begin{minipage}[b]{0.32\textwidth}\centering
		\begin{tikzpicture}[scale=0.9]
			\useasboundingbox (-2.109,-2.270) rectangle (3.035,2.270);
			\draw[gluon] (-1.039,0.000) -- (-1.589,0.000);
			\node at (-1.889,0.000) {$p_{1}$};
			\draw[top] (1.039,1.200) -- (1.039,1.750);
			\node at (1.039,2.050) {$p_{4}$};
			\draw[higgs] (2.078,0.600) -- (2.555,0.875);
			\node at (2.815,1.025) {$p_{5}$};
			\draw[top] (2.078,-0.600) -- (2.555,-0.875);
			\node at (2.815,-1.025) {$p_{3}$};
			\draw[gluon] (1.039,-1.200) -- (1.039,-1.750);
			\node at (1.039,-2.050) {$p_{2}$};
			\draw[massless] (-0.000,0.600) -- (-1.039,0.000);
			\node[proplabel] at (-0.615,0.465) {4};
			\draw[massless] (-1.039,0.000) -- (-0.000,-0.600);
			\node[proplabel] at (-0.615,-0.465) {1};
			\draw[massless] (0.000,0.600) -- (1.039,1.200);
			\node[proplabel] at (0.615,0.735) {6};
			\draw[massive] (1.039,1.200) -- (2.078,0.600);
			\node[proplabel] at (1.464,0.735) {3};
			\draw[massive] (2.078,0.600) -- (2.078,-0.600);
			\node[proplabel] at (1.888,0.000) {8};
			\draw[massless] (2.078,-0.600) -- (1.039,-1.200);
			\node[proplabel] at (1.464,-0.735) {7};
			\draw[massless] (1.039,-1.200) -- (0.000,-0.600);
			\node[proplabel] at (0.615,-0.735) {5};
			\draw[massless] (0.000,0.600) -- (0.000,-0.600);
			\node[proplabel] at (0.190,0.000) {2};
			\fill (0.000,0.600) circle (1.2pt);
			\fill (0.000,-0.600) circle (1.2pt);
		\end{tikzpicture}
		\\[2pt] {\small Family $F_{1}$}
	\end{minipage}\hfill
	\begin{minipage}[b]{0.32\textwidth}\centering
		\begin{tikzpicture}[scale=0.9]
			\useasboundingbox (-2.109,-2.270) rectangle (3.035,2.270);
			\draw[top] (-1.039,0.000) -- (-1.589,0.000);
			\node at (-1.889,0.000) {$p_{4}$};
			\draw[higgs] (1.039,1.200) -- (1.039,1.750);
			\node at (1.039,2.050) {$p_{5}$};
			\draw[top] (2.078,0.600) -- (2.555,0.875);
			\node at (2.815,1.025) {$p_{3}$};
			\draw[gluon] (2.078,-0.600) -- (2.555,-0.875);
			\node at (2.815,-1.025) {$p_{1}$};
			\draw[gluon] (1.039,-1.200) -- (1.039,-1.750);
			\node at (1.039,-2.050) {$p_{2}$};
			\draw[massive] (-0.000,0.600) -- (-1.039,0.000);
			\node[proplabel] at (-0.615,0.465) {8};
			\draw[massless] (-1.039,0.000) -- (-0.000,-0.600);
			\node[proplabel] at (-0.615,-0.465) {6};
			\draw[massive] (0.000,0.600) -- (1.039,1.200);
			\node[proplabel] at (0.615,0.735) {7};
			\draw[massive] (1.039,1.200) -- (2.078,0.600);
			\node[proplabel] at (1.464,0.735) {4};
			\draw[massless] (2.078,0.600) -- (2.078,-0.600);
			\node[proplabel] at (1.888,0.000) {2};
			\draw[massless] (2.078,-0.600) -- (1.039,-1.200);
			\node[proplabel] at (1.464,-0.735) {1};
			\draw[massless] (1.039,-1.200) -- (0.000,-0.600);
			\node[proplabel] at (0.615,-0.735) {3};
			\draw[massless] (0.000,0.600) -- (0.000,-0.600);
			\node[proplabel] at (0.190,0.000) {5};
			\fill (0.000,0.600) circle (1.2pt);
			\fill (0.000,-0.600) circle (1.2pt);
		\end{tikzpicture}
		\\[2pt] {\small Family $F_{5}$}
	\end{minipage}\hfill
	\begin{minipage}[b]{0.32\textwidth}\centering
		\begin{tikzpicture}[scale=0.9]
			\useasboundingbox (-2.109,-2.270) rectangle (3.035,2.270);
			\draw[higgs] (-1.039,0.000) -- (-1.589,0.000);
			\node at (-1.889,0.000) {$p_{5}$};
			\draw[top] (1.039,1.200) -- (1.039,1.750);
			\node at (1.039,2.050) {$p_{4}$};
			\draw[gluon] (2.078,0.600) -- (2.555,0.875);
			\node at (2.815,1.025) {$p_{1}$};
			\draw[gluon] (2.078,-0.600) -- (2.555,-0.875);
			\node at (2.815,-1.025) {$p_{2}$};
			\draw[top] (1.039,-1.200) -- (1.039,-1.750);
			\node at (1.039,-2.050) {$p_{3}$};
			\draw[massive] (-0.000,0.600) -- (-1.039,0.000);
			\node[proplabel] at (-0.615,0.465) {2};
			\draw[massive] (-1.039,0.000) -- (-0.000,-0.600);
			\node[proplabel] at (-0.615,-0.465) {8};
			\draw[massive] (0.000,0.600) -- (1.039,1.200);
			\node[proplabel] at (0.615,0.735) {1};
			\draw[massless] (1.039,1.200) -- (2.078,0.600);
			\node[proplabel] at (1.464,0.735) {4};
			\draw[massless] (2.078,0.600) -- (2.078,-0.600);
			\node[proplabel] at (1.888,0.000) {3};
			\draw[massless] (2.078,-0.600) -- (1.039,-1.200);
			\node[proplabel] at (1.464,-0.735) {5};
			\draw[massive] (1.039,-1.200) -- (0.000,-0.600);
			\node[proplabel] at (0.615,-0.735) {6};
			\draw[massless] (0.000,0.600) -- (0.000,-0.600);
			\node[proplabel] at (0.190,0.000) {7};
			\fill (0.000,0.600) circle (1.2pt);
			\fill (0.000,-0.600) circle (1.2pt);
		\end{tikzpicture}
		\\[2pt] {\small Family $F_{9}$}
	\end{minipage}
	\\[12pt]
	\begin{minipage}[b]{0.32\textwidth}\centering
		\begin{tikzpicture}[scale=0.9]
			\useasboundingbox (-2.109,-2.270) rectangle (3.035,2.270);
			\draw[gluon] (-1.200,0.600) -- (-1.589,0.989);
			\node at (-1.801,1.201) {$p_{1}$};
			\draw[gluon] (-1.200,-0.600) -- (-1.589,-0.989);
			\node at (-1.801,-1.201) {$p_{2}$};
			\draw[top] (1.141,0.971) -- (1.311,1.494);
			\node at (1.404,1.779) {$p_{4}$};
			\draw[higgs] (1.847,0.000) -- (2.397,0.000);
			\node at (2.697,0.000) {$p_{5}$};
			\draw[top] (1.141,-0.971) -- (1.311,-1.494);
			\node at (1.404,-1.779) {$p_{3}$};
			\draw[massless] (0.000,0.600) -- (-1.200,0.600);
			\node[proplabel] at (-0.600,0.410) {4};
			\draw[massless] (-1.200,0.600) -- (-1.200,-0.600);
			\node[proplabel] at (-1.010,0.000) {1};
			\draw[massless] (-1.200,-0.600) -- (-0.000,-0.600);
			\node[proplabel] at (-0.600,-0.410) {2};
			\draw[massless] (0.000,0.600) -- (1.141,0.971);
			\node[proplabel] at (0.629,0.605) {6};
			\draw[massive] (1.141,0.971) -- (1.847,0.000);
			\node[proplabel] at (1.340,0.374) {3};
			\draw[massive] (1.847,0.000) -- (1.141,-0.971);
			\node[proplabel] at (1.340,-0.374) {8};
			\draw[massless] (1.141,-0.971) -- (0.000,-0.600);
			\node[proplabel] at (0.629,-0.605) {7};
			\draw[massless] (0.000,0.600) -- (0.000,-0.600);
			\node[proplabel] at (0.190,0.000) {5};
			\fill (0.000,0.600) circle (1.2pt);
			\fill (0.000,-0.600) circle (1.2pt);
		\end{tikzpicture}
		\\[2pt] {\small Family $F_{11}$}
	\end{minipage}\hfill
	\begin{minipage}[b]{0.32\textwidth}\centering
		\begin{tikzpicture}[scale=0.9]
			\useasboundingbox (-2.109,-2.270) rectangle (3.035,2.270);
			\draw[gluon] (-1.200,0.600) -- (-1.589,0.989);
			\node at (-1.801,1.201) {$p_{1}$};
			\draw[top] (-1.200,-0.600) -- (-1.589,-0.989);
			\node at (-1.801,-1.201) {$p_{3}$};
			\draw[gluon] (1.141,0.971) -- (1.311,1.494);
			\node at (1.404,1.779) {$p_{2}$};
			\draw[top] (1.847,0.000) -- (2.397,0.000);
			\node at (2.697,0.000) {$p_{4}$};
			\draw[higgs] (1.141,-0.971) -- (1.311,-1.494);
			\node at (1.404,-1.779) {$p_{5}$};
			\draw[massless] (0.000,0.600) -- (-1.200,0.600);
			\node[proplabel] at (-0.600,0.410) {2};
			\draw[massless] (-1.200,0.600) -- (-1.200,-0.600);
			\node[proplabel] at (-1.010,0.000) {1};
			\draw[massive] (-1.200,-0.600) -- (-0.000,-0.600);
			\node[proplabel] at (-0.600,-0.410) {3};
			\draw[massless] (0.000,0.600) -- (1.141,0.971);
			\node[proplabel] at (0.629,0.605) {5};
			\draw[massless] (1.141,0.971) -- (1.847,0.000);
			\node[proplabel] at (1.340,0.374) {7};
			\draw[massive] (1.847,0.000) -- (1.141,-0.971);
			\node[proplabel] at (1.340,-0.374) {8};
			\draw[massive] (1.141,-0.971) -- (0.000,-0.600);
			\node[proplabel] at (0.629,-0.605) {6};
			\draw[massless] (0.000,0.600) -- (0.000,-0.600);
			\node[proplabel] at (0.190,0.000) {4};
			\fill (0.000,0.600) circle (1.2pt);
			\fill (0.000,-0.600) circle (1.2pt);
		\end{tikzpicture}
		\\[2pt] {\small Family $F_{13}$}
	\end{minipage}\hfill
	\begin{minipage}[b]{0.32\textwidth}\centering
		\begin{tikzpicture}[scale=0.9]
			\useasboundingbox (-2.109,-2.270) rectangle (3.035,2.270);
			\draw[higgs] (-1.200,0.600) -- (-1.589,0.989);
			\node at (-1.801,1.201) {$p_{5}$};
			\draw[top] (-1.200,-0.600) -- (-1.589,-0.989);
			\node at (-1.801,-1.201) {$p_{3}$};
			\draw[top] (1.141,0.971) -- (1.311,1.494);
			\node at (1.404,1.779) {$p_{4}$};
			\draw[gluon] (1.847,0.000) -- (2.397,0.000);
			\node at (2.697,0.000) {$p_{1}$};
			\draw[gluon] (1.141,-0.971) -- (1.311,-1.494);
			\node at (1.404,-1.779) {$p_{2}$};
			\draw[massive] (0.000,0.600) -- (-1.200,0.600);
			\node[proplabel] at (-0.600,0.410) {2};
			\draw[massive] (-1.200,0.600) -- (-1.200,-0.600);
			\node[proplabel] at (-1.010,0.000) {8};
			\draw[massless] (-1.200,-0.600) -- (-0.000,-0.600);
			\node[proplabel] at (-0.600,-0.410) {7};
			\draw[massive] (0.000,0.600) -- (1.141,0.971);
			\node[proplabel] at (0.629,0.605) {1};
			\draw[massless] (1.141,0.971) -- (1.847,0.000);
			\node[proplabel] at (1.340,0.374) {4};
			\draw[massless] (1.847,0.000) -- (1.141,-0.971);
			\node[proplabel] at (1.340,-0.374) {3};
			\draw[massless] (1.141,-0.971) -- (0.000,-0.600);
			\node[proplabel] at (0.629,-0.605) {5};
			\draw[massless] (0.000,0.600) -- (0.000,-0.600);
			\node[proplabel] at (0.190,0.000) {6};
			\fill (0.000,0.600) circle (1.2pt);
			\fill (0.000,-0.600) circle (1.2pt);
		\end{tikzpicture}
		\\[2pt] {\small Family $F_{17}$}
	\end{minipage}
	\caption{Top sectors of the independent integral families. Thick red lines are propagators of mass $m_t$, thin lines are massless propagators.}
	\label{fig:families}
\end{figure}
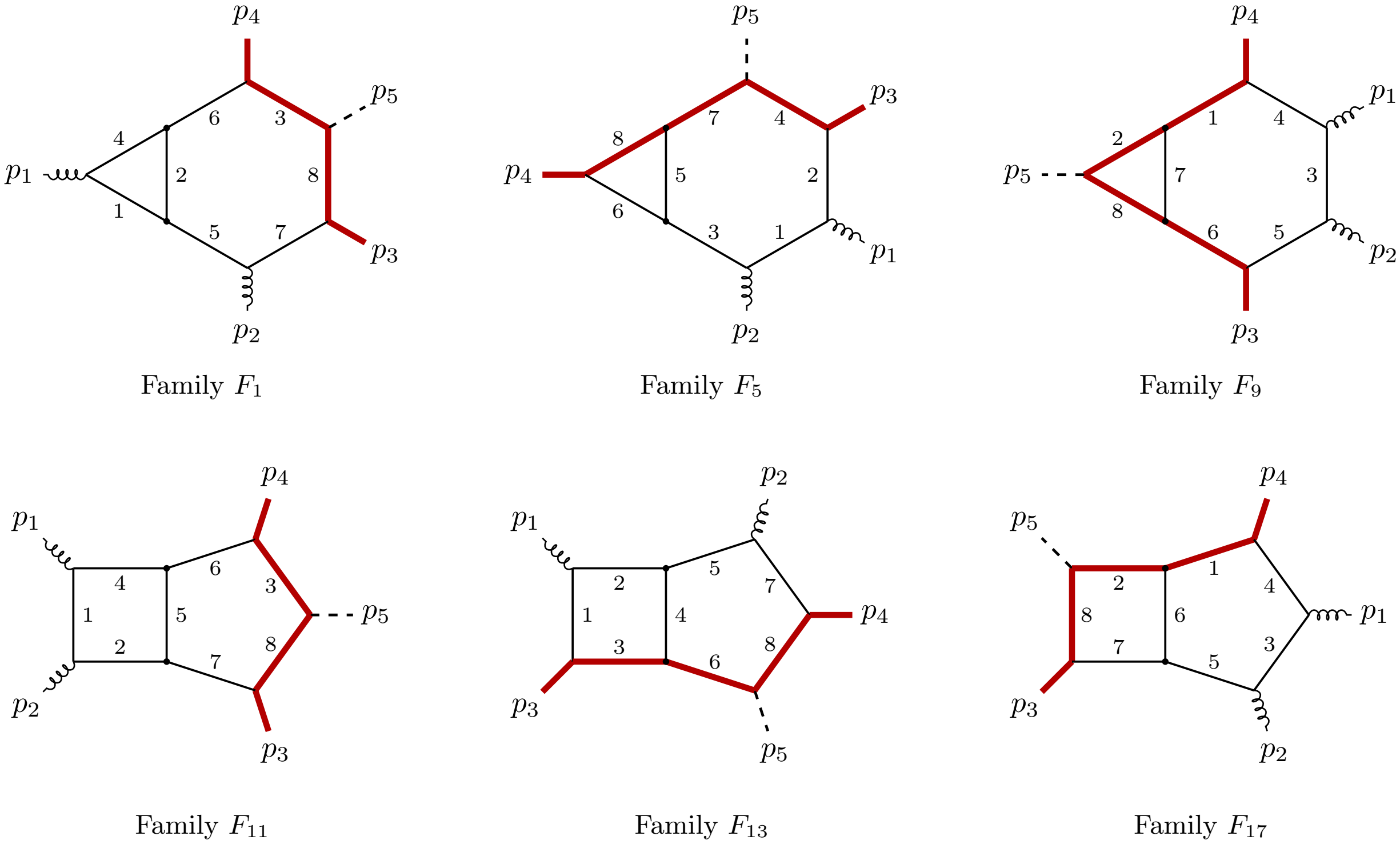

The one-loop integrals belong to two families, which we take to be the topology $A$ of Ref.~\cite{Buccioni:2023okz} and the corresponding one under the exchange $p_1 \leftrightarrow p_2$. At two loops, all integrals belong to twenty planar families, which we label by $F_1,\dots,F_{20}$. 
The loop integrals of each two-loop family $F$ have the form
\begin{equation}
	I^{(F)}_{\nu_1, \dots, \nu_{11}} = \int \left(\prod_{l = 1}^{2} e^{\eps \gamma_E} \frac{\mathrm{d}^dk_l}{\ii \pi^{d/2}} \right) \prod_{j = 1}^{11} \frac{1}{D_{F,j}^{\nu_j}} \,,
	\label{eq:integrals}
\end{equation}
where $\nu_j \in \mathbb{Z}$ and $D_{F,j}$ are inverse propagators. In every family, the first eight inverse propagators define the top sector, while the last three are ISPs, so that $\nu_9, \nu_{10}, \nu_{11} \leq 0$. 
The two-loop families are related by permutations of the external momenta:
\begin{equation}
	\begin{aligned}
		F_{n+1}&=F_{n}\big|_{p_1\leftrightarrow p_2} \,, \quad && n \in \left\{1,5,9,11,13,17 \right\}\,,\\
		F_{n+2}&=F_{n}\big|_{p_3\leftrightarrow p_4} \,, \quad && n \in \left\{1,5,13,17 \right\}\,, \\
		F_{n+3}&=F_{n}\big|_{(p_1\leftrightarrow p_2,p_3\leftrightarrow p_4)} \,, \quad && n \in \left\{1,5,13,17 \right\} \,.
	\end{aligned}
	\label{eq:crossings}
\end{equation}
Modding out by these relations, only six two-loop families are independent.
We choose them as $F_1$, $F_5$, $F_9$, $F_{11}$, $F_{13}$, $F_{17}$.
We show their top-sector graphs in \cref{fig:families} and list their inverse propagators in \cref{tab:families}.
The top sectors of families $F_1,\dots,F_{10}$ have the hexagon--triangle topology, while those of $F_{11},\dots,F_{20}$ are pentagon--boxes.
\begin{table}[h]
	\centering
	\begin{tabular}{@{}llll@{}}
		\toprule
		& $F_{1}$ & $F_{5}$ & $F_{9}$ \\
		\midrule
		$D_{1}$ & $k_1^2$ & $k_1^2$ & $(k_1-p_{14})^2-m_t^2$ \\
		$D_{2}$ & $k_2^2$ & $(k_1-p_1)^2$ & $(k_1+k_2-p_{14})^2-m_t^2$ \\
		$D_{3}$ & $(k_1-k_2-p_{14})^2-m_t^2$ & $(k_1+p_2)^2$ & $k_1^2$ \\
		$D_{4}$ & $(k_1-p_1)^2$ & $(k_1-p_{13})^2-m_t^2$ & $(k_1-p_1)^2$ \\
		$D_{5}$ & $(k_1-k_2)^2$ & $k_2^2$ & $(k_1+p_2)^2$ \\
		$D_{6}$ & $(k_1-k_2-p_1)^2$ & $(k_1-k_2+p_2)^2$ & $(k_1+p_{23})^2-m_t^2$ \\
		$D_{7}$ & $(k_1-k_2+p_2)^2$ & $(k_1+p_{24})^2-m_t^2$ & $k_2^2$ \\
		$D_{8}$ & $(k_1-k_2+p_{23})^2-m_t^2$ & $(k_1-k_2+p_{24})^2-m_t^2$ & $(k_1+k_2+p_{23})^2-m_t^2$ \\
		\midrule
		$D_{9}$ & $(k_2+p_2)^2$ & $(k_2-p_1)^2$ & $(k_2+p_3)^2$ \\
		$D_{10}$ & $(k_2+p_3)^2$ & $(k_2-p_3)^2$ & $(k_2+p_4)^2$ \\
		$D_{11}$ & $(k_2+p_4)^2$ & $(k_1-k_2)^2$ & $(k_1+k_2)^2$ \\
		\bottomrule
	\end{tabular}
	\\[10pt]
	\begin{tabular}{@{}llll@{}}
		\toprule
		& $F_{11}$ & $F_{13}$ & $F_{17}$ \\
		\midrule
		$D_{1}$ & $k_1^2$ & $k_1^2$ & $(k_1-p_{14})^2-m_t^2$ \\
		$D_{2}$ & $(k_1+p_2)^2$ & $(k_1-p_1)^2$ & $(k_1-k_2-p_{14})^2-m_t^2$ \\
		$D_{3}$ & $(k_1+k_2-p_{14})^2-m_t^2$ & $(k_1+p_3)^2-m_t^2$ & $k_1^2$ \\
		$D_{4}$ & $(k_1-p_1)^2$ & $k_2^2$ & $(k_1-p_1)^2$ \\
		$D_{5}$ & $k_2^2$ & $(k_1+k_2-p_1)^2$ & $(k_1+p_2)^2$ \\
		$D_{6}$ & $(k_1+k_2-p_1)^2$ & $(k_1+k_2+p_3)^2-m_t^2$ & $k_2^2$ \\
		$D_{7}$ & $(k_1+k_2+p_2)^2$ & $(k_1+k_2-p_{12})^2$ & $(k_1-k_2+p_2)^2$ \\
		$D_{8}$ & $(k_1+k_2+p_{23})^2-m_t^2$ & $(k_1+k_2-p_{124})^2-m_t^2$ & $(k_1-k_2+p_{23})^2-m_t^2$ \\
		\midrule
		$D_{9}$ & $(k_2+p_3)^2$ & $(k_2+p_2)^2$ & $(k_2-p_3)^2$ \\
		$D_{10}$ & $(k_2+p_4)^2$ & $(k_2+p_4)^2$ & $(k_2-p_4)^2$ \\
		$D_{11}$ & $(k_1+k_2)^2$ & $(k_1+k_2)^2$ & $(k_1-k_2)^2$ \\
		\bottomrule
	\end{tabular}
	\caption{Inverse propagators of the independent families. The other families follow from \cref{eq:crossings}. $D_9$, $D_{10}$, $D_{11}$ are irreducible scalar products. We used the shorthand $p_{i_1 \cdots i_k} = p_{i_1} + \cdots + p_{i_k}$.}
	\label{tab:families}
\end{table}

We obtain bases of master integrals by solving integration-by-parts (IBP) relations~\cite{Tkachov:1981wb,Chetyrkin:1981qh} at fixed kinematics with \textsc{Kira}~\cite{Lange:2025fba} following the Laporta algorithm~\cite{Laporta:2000dsw}. 
We do so for each family separately and then account for the external mappings between integrals of different families.
The numbers of master integrals are in \cref{tab:mis}.
The external mappings reduce the total number of master integrals from 2524 to 674.
When applying the external mappings, we prefer pentagon--box over hexagon--triangle integrals, following the order
$F_{11} \to F_{12} \to \ldots \to F_{20} \to F_1 \to \ldots \to F_{10}$.
We give the resulting basis in our ancillary files~\cite{zenodo}.
We emphasise that the choice of basis has no impact on our calculation, as we evaluate the unreduced scalar loop integrals appearing in the integrands of~\cref{eq:Bints} directly with \textsc{AMFlow} (see \cref{sec:evaluation}).
We report this information here to assess the complexity of the problem, facilitate cross-checks, and inform future studies. \Cref{tab:mis} summarises the master integral analysis.
\begin{table}[h!]
	\centering
	\begin{tabular}{llllll}
		\toprule
		Families & Topology &  MIs per family & Total MIs & MIs after mappings & Top-sector MIs per family \\
		\midrule
		$F_{1}$--$F_4$ & Hexagon--triangle & 46 & 184 & 0 & 0 \\
		$F_{5}$--$F_8$ & Hexagon--triangle & 105 & 420 & 0 & 0 \\
		$F_{9}$--$F_{10}$ & Hexagon--triangle & 165 & 330 & 15 & 0 \\
		$F_{11}$--$F_{12}$ & Pentagon--box & 111 & 222 & 174 & 3  \\
		$F_{13}$--$F_{16}$ & Pentagon--box & 156 & 624 & 343 & 3 \\
		$F_{17}$--$F_{20}$ & Pentagon--box & 186 & 744 & 142 & 4 \\
		\bottomrule
	\end{tabular}
	\caption{Summary of the master integral (MI) analysis.
The first two columns identify the families and their topology.
The third and fourth columns report the number of MIs of each family and summed over the crossed families, without accounting for external mappings.
The fifth column shows the number of MIs once the external mappings have been taken into account, with the ordering described in the text.
The final column gives the number of MIs in the top sector of each family.
	}
	\label{tab:mis}
\end{table}
We note that the top sectors of all the hexagon--triangle families are reducible, as expected from similar calculations with different mass configurations. 
Moreover, once mappings have been applied, no master integrals are associated with the families $F_1$--$F_8$ and only $15$ master integrals, all of them products of one-loop integrals, appear in $F_9$ and $F_{10}$. 
The top sectors of the pentagon--box families are described by three master integrals for the families $F_{11}$--$F_{16}$, and four for $F_{17}$--$F_{20}$. 

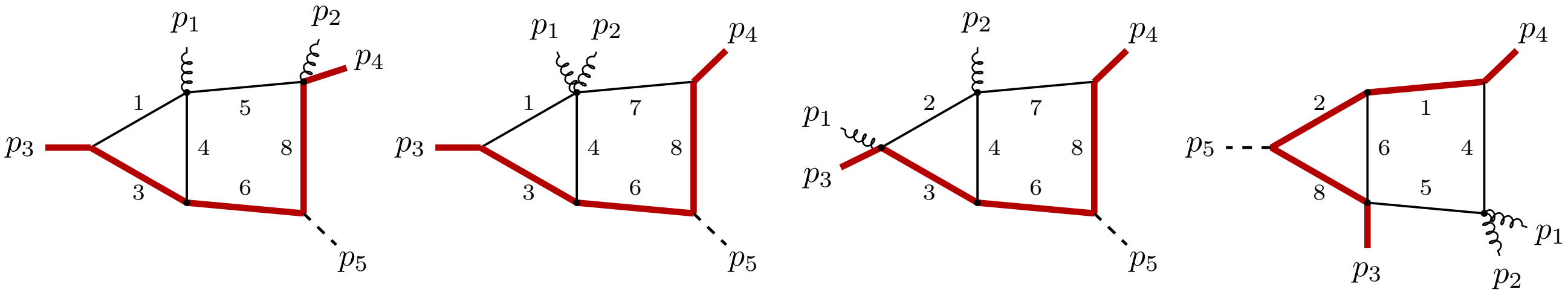
\begin{figure}[t]
	\centering
	\begin{minipage}[b]{0.24\textwidth}\centering
		\begin{tikzpicture}[scale=0.9]
			\useasboundingbox (-2.430,-1.950) rectangle (2.620,1.950);
			\draw[gluon] (0.000,0.670) -- (0.000,1.220);
			\node at (0.000,1.520) {$p_{1}$};
			\draw[gluon] (1.420,0.800) -- (1.608,1.317);
			\node at (1.711,1.599) {$p_{2}$};
			\draw[top] (-1.170,0.000) -- (-1.720,0.000);
			\node at (-2.020,0.000) {$p_{3}$};
			\draw[top] (1.420,0.800) -- (1.943,0.970);
			\node at (2.228,1.063) {$p_{4}$};
			\draw[higgs] (1.420,-0.800) -- (1.816,-1.182);
			\node at (2.031,-1.390) {$p_{5}$};
			\draw[massless] (0.000,0.670) -- (-1.170,0.000);
			\node[proplabel] at (-0.585,0.543) {1};
			\draw[massive] (-1.170,0.000) -- (0.000,-0.670);
			\node[proplabel] at (-0.585,-0.543) {3};
			\draw[massless] (0.000,0.670) -- (1.420,0.800);
			\node[proplabel] at (0.711,0.485) {5};
			\draw[massive] (1.420,0.800) -- (1.420,-0.800);
			\node[proplabel] at (1.212,0.000) {8};
			\draw[massive] (1.420,-0.800) -- (0.000,-0.670);
			\node[proplabel] at (0.711,-0.485) {6};
			\draw[massless] (0.000,0.670) -- (0.000,-0.670);
			\node[proplabel] at (0.205,0.000) {4};
			\fill (0.000,0.670) circle (1.2pt);
			\fill (0.000,-0.670) circle (1.2pt);
			\fill (1.420,0.800) circle (1.2pt);
		\end{tikzpicture}
		\\[2pt] {\small (a) Family $F_{13}$}
	\end{minipage}\hfill
	\begin{minipage}[b]{0.24\textwidth}\centering
		\begin{tikzpicture}[scale=0.9]
			\useasboundingbox (-2.430,-1.950) rectangle (2.620,1.950);
			\draw[gluon] (0.000,0.670) -- (-0.241,1.164);
			\node at (-0.373,1.434) {$p_{1}$};
			\draw[gluon] (0.000,0.670) -- (0.241,1.164);
			\node at (0.373,1.434) {$p_{2}$};
			\draw[top] (-1.170,0.000) -- (-1.720,0.000);
			\node at (-2.020,0.000) {$p_{3}$};
			\draw[top] (1.420,0.800) -- (1.816,1.182);
			\node at (2.031,1.390) {$p_{4}$};
			\draw[higgs] (1.420,-0.800) -- (1.816,-1.182);
			\node at (2.031,-1.390) {$p_{5}$};
			\draw[massless] (0.000,0.670) -- (-1.170,0.000);
			\node[proplabel] at (-0.585,0.543) {1};
			\draw[massive] (-1.170,0.000) -- (0.000,-0.670);
			\node[proplabel] at (-0.585,-0.543) {3};
			\draw[massless] (0.000,0.670) -- (1.420,0.800);
			\node[proplabel] at (0.711,0.485) {7};
			\draw[massive] (1.420,0.800) -- (1.420,-0.800);
			\node[proplabel] at (1.212,0.000) {8};
			\draw[massive] (1.420,-0.800) -- (0.000,-0.670);
			\node[proplabel] at (0.711,-0.485) {6};
			\draw[massless] (0.000,0.670) -- (0.000,-0.670);
			\node[proplabel] at (0.205,0.000) {4};
			\fill (0.000,0.670) circle (1.2pt);
			\fill (0.000,-0.670) circle (1.2pt);
		\end{tikzpicture}
		\\[2pt] {\small (b) Family $F_{13}$}
	\end{minipage}
	\hfill
	\begin{minipage}[b]{0.24\textwidth}\centering
		\begin{tikzpicture}[scale=0.9]
			\useasboundingbox (-2.430,-1.950) rectangle (2.620,1.950);
			\draw[gluon] (-1.170,0.000) -- (-1.664,0.241);
			\node at (-1.934,0.373) {$p_{1}$};
			\draw[gluon] (0.000,0.670) -- (0.000,1.220);
			\node at (0.000,1.520) {$p_{2}$};
			\draw[top] (-1.170,0.000) -- (-1.664,-0.241);
			\node at (-1.934,-0.373) {$p_{3}$};
			\draw[top] (1.420,0.800) -- (1.816,1.182);
			\node at (2.031,1.390) {$p_{4}$};
			\draw[higgs] (1.420,-0.800) -- (1.816,-1.182);
			\node at (2.031,-1.390) {$p_{5}$};
			\draw[massless] (0.000,0.670) -- (-1.170,0.000);
			\node[proplabel] at (-0.585,0.543) {2};
			\draw[massive] (-1.170,0.000) -- (0.000,-0.670);
			\node[proplabel] at (-0.585,-0.543) {3};
			\draw[massless] (0.000,0.670) -- (1.420,0.800);
			\node[proplabel] at (0.711,0.485) {7};
			\draw[massive] (1.420,0.800) -- (1.420,-0.800);
			\node[proplabel] at (1.212,0.000) {8};
			\draw[massive] (1.420,-0.800) -- (0.000,-0.670);
			\node[proplabel] at (0.711,-0.485) {6};
			\draw[massless] (0.000,0.670) -- (0.000,-0.670);
			\node[proplabel] at (0.205,0.000) {4};
			\fill (0.000,0.670) circle (1.2pt);
			\fill (0.000,-0.670) circle (1.2pt);
			\fill (-1.170,0.000) circle (1.2pt);
		\end{tikzpicture}
		\\[2pt] {\small (c) Family $F_{13}$}
	\end{minipage}\hfill
	\begin{minipage}[b]{0.24\textwidth}\centering
		\begin{tikzpicture}[scale=0.9]
			\useasboundingbox (-2.430,-1.950) rectangle (2.620,1.950);
			\draw[gluon] (1.420,-0.800) -- (1.943,-0.970);
			\node at (2.228,-1.063) {$p_{1}$};
			\draw[gluon] (1.420,-0.800) -- (1.608,-1.317);
			\node at (1.711,-1.599) {$p_{2}$};
			\draw[top] (0.000,-0.670) -- (0.000,-1.220);
			\node at (0.000,-1.520) {$p_{3}$};
			\draw[top] (1.420,0.800) -- (1.816,1.182);
			\node at (2.031,1.390) {$p_{4}$};
			\draw[higgs] (-1.170,0.000) -- (-1.720,0.000);
			\node at (-2.020,0.000) {$p_{5}$};
			\draw[massive] (0.000,0.670) -- (-1.170,0.000);
			\node[proplabel] at (-0.585,0.543) {2};
			\draw[massive] (-1.170,0.000) -- (0.000,-0.670);
			\node[proplabel] at (-0.585,-0.543) {8};
			\draw[massive] (0.000,0.670) -- (1.420,0.800);
			\node[proplabel] at (0.711,0.485) {1};
			\draw[massless] (1.420,0.800) -- (1.420,-0.800);
			\node[proplabel] at (1.212,0.000) {4};
			\draw[massless] (1.420,-0.800) -- (0.000,-0.670);
			\node[proplabel] at (0.711,-0.485) {5};
			\draw[massless] (0.000,0.670) -- (0.000,-0.670);
			\node[proplabel] at (0.205,0.000) {6};
			\fill (0.000,0.670) circle (1.2pt);
			\fill (0.000,-0.670) circle (1.2pt);
			\fill (1.420,-0.800) circle (1.2pt);
		\end{tikzpicture}
		\\[2pt] {\small (d) Family $F_{17}$}
	\end{minipage}
	\caption{Representative sectors with elliptic maximal cuts. 
	Swapping $p_3 \leftrightarrow p_4$ in subfigures~(b) and (c) yields elliptic sectors of $F_{17}$.}
	\label{fig:ttH-elliptic-sectors}
\end{figure}

Finally, we briefly comment on the analytic structure of the master integrals. 
In Refs.~\cite{FebresCordero:2023pww,Devoto:2026rkh}, the authors computed the master integrals of our family $F_{11}$ and a six-propagator subsector of our hexagon--triangle families, showing that the corresponding master integrals can be expressed in terms of iterated integrals with logarithmic integration kernels, for which well-established techniques are available.
However, as also anticipated in Ref.~\cite{FebresCordero:2023pww}, the maximal cuts of some box--triangle subsectors in families $F_{13}$ and $F_{17}$ involve periods of elliptic curves, similarly to the cases of \ttW~\cite{Becchetti:2025qlu} and \ttj production~\cite{Badger:2024fgb,Becchetti:2025oyb} (see~\cref{fig:ttH-elliptic-sectors}).

\subsection{Evaluation of the loop integrals}
\label{sec:evaluation}

We evaluate all the scalar integrals appearing in the bare amplitude projections, including those of the amplitudes with mass-counterterm insertions,
with \textsc{AMFlow 2.0}~\cite{Liu:2022chg,Liu:2017jxz,Huang:2026rjb} interfaced to \textsc{Kira}~\cite{Lange:2025fba} and \textsc{Ratracer}~\cite{Magerya:2022hvj} for the IBP reductions.
The two-loop bare amplitude projections contain 78770 distinct integrals. 
Of these, 18942 are scaleless and thus vanish in dimensional regularisation, so that 59828 integrals have to be evaluated. 
Each integral is computed as a Laurent series around $\eps = 0$ to the order required to obtain the two-loop finite remainders through $\mathcal{O}(\eps^0)$.
We recall that the projection matrix $M$ in~\cref{eq:Mmatrix} does not depend on $\eps$.
Moreover, in the bare amplitudes, $\eps$ appears in the coefficients of the scalar integrals only in the numerator.
As a result, expanding the scalar integrals up to $\mathcal{O}(\eps^k)$ yields the bare amplitudes through the same order.
Therefore, the two-loop integrals are needed up to $\mathcal{O}(\eps^0)$. 
As follows from \cref{eq:Aren,eq:finiteremainders},
the one-loop amplitude with no mass-counterterm insertions is multiplied by poles up to $1/\eps^2$ coming from IR subtraction, and so it is needed through $\mathcal{O}(\eps^2)$. 
The one-loop amplitude with a mass-counterterm insertion is instead multiplied by poles up to $1/\eps$ coming from UV renormalisation, hence it is needed up to $\mathcal{O}(\eps)$. 

\begin{table}[h]
	\centering
	\begin{tabular}{cccc}
		\toprule
		IBP reduction & DE derivation & DE solution & Other \\
		\midrule
		8.0\% & 49.7\% & 34.6\% & 7.7\% \\
		\bottomrule
	\end{tabular}
	\caption{Percentages of the total wall-clock time spent by \textsc{AMFlow} in its main steps, across all evaluations performed for this work.
	``IBP reduction'' refers to the reduction of the target integrals to master integrals. 
	We used 14 threads and repeated each evaluation with 30- and 40-digit target precision (see \cref{sec:checks}).}
	\label{tab:timings}
\end{table}

The evaluation of all two-loop scalar integrals with 40-digit target precision requires around 10 hours of wall-clock time per point
on a single machine (Intel Xeon Gold 6330 CPU @ 2.00GHz), where we run eight families at a time in parallel, each using 14 threads.
In~\cref{tab:timings}, we report the percentages of the total runtime for the main steps in the evaluation of the integrals. 
The most time-consuming step is the derivation of the differential equations. 
This step takes roughly half of the total runtime, and consists of differentiating the master integrals with respect to the auxiliary mass and reducing the derivatives to master integrals. 
The solution of the differential equations, performed with \textsc{AMFlow}'s \texttt{C++} solver, is the second most expensive part of the evaluation, with about a third of the total runtime. 
While the IBP reduction and the derivation of the differential equations are parallelised, the solution of the differential equations is single-threaded, so its share of the wall-clock time is larger than its share of the CPU time.

The values of the loop integrals are multiplied by their rational coefficients and summed to obtain the bare amplitude projections with and without mass-counterterm insertions, as in~\cref{eq:Bints}.
We then combine them according to~\cref{eq:Aren,eq:finiteremainders,eq:Bfin} to obtain the finite-remainder projections $B_{{\rm fin},i}^{(\ell)}$ through $\mathcal{O}(\eps^2)$ at one loop and $\mathcal{O}(\eps^0)$ at two loops.
The rational coefficients are known analytically and are evaluated exactly at rational phase-space points, so the only source of numerical uncertainty is the finite precision of the loop integrals.
To estimate it, we evaluate the integrals with 30- and 40-digit target precision and take the relative difference between the resulting values of the finite remainders as a conservative estimate of the uncertainty on the 40-digit results.
The poles in $\eps$ cancel within this uncertainty.

\subsection{Checks}
\label{sec:checks}

We performed the following checks to validate our results.

\paragraph{Numerical precision.}
As described in~\cref{sec:evaluation}, we evaluated all two-loop integrals with both 30- and 40-digit target precision. We estimate the relative uncertainty of our results from the relative difference between the two evaluations, normalised to the 40-digit one. At all the points we evaluated, the two evaluations of the two-loop finite remainders agree to at least 27 digits. Since this difference estimates the uncertainty of the 30-digit results, it is a conservative estimate for the 40-digit values.

\paragraph{Pole cancellation.}
As anticipated in~\cref{sec:evaluation}, we verified numerically that the poles in $\eps$ cancel in the finite remainders: the coefficients of the poles in $\eps$, normalised to the finite part, are of order $10^{-28}$ with 30-digit integrals and $10^{-47}$ with 40-digit integrals.
This confirms that the singularities of the bare amplitudes agree with the UV and IR structure described in~\cref{sec:uvir}.

\paragraph{One-loop comparison.}
We compared our one-loop results with those of Ref.~\cite{Buccioni:2023okz} through $\mathcal{O}(\eps^2)$, restricted to the leading-colour contributions.
Evaluating the one-loop integrals with a target precision of 100 digits, we find a relative agreement of at least 106 digits for the form factors and 104 digits for the finite remainders.

\paragraph{Scaling.}
The finite-remainder form factors are homogeneous functions of $\vec{x}$ and $\mu^2$: for any positive $\alpha$,
\begin{align}
	\frac{F^{(\ell)}_{{\rm fin}, i}\left(\alpha \vec{x}, \alpha \mu^2 \right)}{F^{(\ell)}_{{\rm fin},i}\left(\vec{x}, \mu^2 \right)} = \alpha^{-3} \,.
	\label{eq:scaling}
\end{align}
This is a non-trivial check: at $\alpha\vec{x}$ all integrals are evaluated anew, and the logarithms of $\mu^2$ from UV renormalisation and IR subtraction must combine correctly.
We carried out this check at $\vec{x} = X_1$ (see \cref{eq:points}), with $\mu^2 = m_t^2$ and $\alpha = 10$, evaluating the two-loop integrals with both 30- and 40-digit target precision.
\Cref{tab:scaling} shows the estimated uncertainty and the largest relative deviation from \cref{eq:scaling}, namely
\begin{align}
\Delta_{\textrm{scaling}} \equiv \max_{\substack{i=1,\ldots,16\\ k=1,2}} \left| \frac{ F^{(2)}_{{\rm fin}, k, i}(\alpha \vec{x}, \alpha \mu^2) - \alpha^{-3} F^{(2)}_{{\rm fin},k,i}(\vec{x}, \mu^2) }{ F^{(2)}_{{\rm fin},k, i}(\alpha \vec{x}, \alpha \mu^2)} \right|_{\vec{x}=X_1, \, \mu=m_t, \,\alpha=10} \,,\label{eq:scalingtest}
\end{align}
with 40-digit integrals.  In the previous equation, the index $i$ refers to the tensor structure, while the index $k$ (usually omitted for brevity, as stated above) refers to the colour structure.
\begin{table}[h]
	\centering
	\begin{tabular}{lccc}
		\toprule
		& $N_c^2$ & $N_c n_l$ & $n_l^2$ \\
		\midrule
		Uncertainty & $1\cdot10^{-28}$ & $2\cdot10^{-28}$ & $2\cdot10^{-30}$ \\
		$\Delta_{\textrm{scaling}}$     & $2\cdot10^{-47}$ & $9\cdot10^{-47}$ & $2\cdot10^{-46}$ \\
		\bottomrule
	\end{tabular}
	\caption{Largest estimated uncertainty and relative difference $\Delta_{\textrm{scaling}}$ in \cref{eq:scalingtest}, over the 16 form factors and the two colour structures, at the point $X_1$, with 40-digit integrals, term by term in the expansion in $N_c$ and $n_l$.}
	\label{tab:scaling}
\end{table}

\paragraph{Gauge invariance.}
We replace the polarisation vector of the first gluon by its momentum, $\varepsilon_1\mapsto p_1$, in the bare one- and two-loop amplitudes.
The resulting objects, which we call Ward amplitudes, must vanish by gauge invariance, since the second gluon is physically polarised and the top quarks are on shell.
As the condition $\varepsilon_1\cdot p_2=0$ can no longer be imposed, we keep the conditions $\varepsilon_2\cdot p_2=\varepsilon_2\cdot p_1=0$ of \cref{eq:gauge} for the second gluon only, together with its polarisation sum, \cref{eq:polsum}.
We project the Ward amplitudes onto the eight tensors
\begin{equation}
	\begin{aligned}
		T^W_1 & = \ep23 \, \bar v(p_4) u(p_3) \,, & \qquad
		T^W_2 & = \ep24 \, \bar v(p_4) u(p_3) \,, \\
		T^W_3 & = \ep23 \, \bar v(p_4) \slashed p_1 u(p_3) \,, & \qquad
		T^W_4 & = \ep24 \, \bar v(p_4) \slashed p_1 u(p_3) \,, \\
		T^W_5 & = \ep23 \, \bar v(p_4) \slashed p_2 u(p_3) \,, & \qquad
		T^W_6 & = \ep24 \, \bar v(p_4) \slashed p_2 u(p_3) \,, \\
		T^W_7 & = \ep23 \, \bar v(p_4) \slashed p_1 \slashed p_2 u(p_3) \,, & \qquad
		T^W_8 & = \ep24 \, \bar v(p_4) \slashed p_1 \slashed p_2 u(p_3) \,,
	\end{aligned}
	\label{eq:wardtensors}
\end{equation}
which are independent in four dimensions and correspond to the $2\times4$ helicity configurations of the second gluon and of the top quarks. 
Since the tensors are independent in four dimensions, the Ward amplitudes vanish if and only if all their projections do. We compute them with the same framework, replacing $\varepsilon_1$ by $p_1$ before projecting onto the tensors of \cref{eq:wardtensors} as in \cref{eq:preformfactors}.
Since the external top quarks are on shell with mass $m_t$, the Ward identity is satisfied only once the top-quark mass has been renormalised in the on-shell scheme. We therefore need to include the mass-counterterm insertions of \cref{eq:mctexpansion}, but not the remaining renormalisation constants of \cref{eq:renormalisation} since they multiply the whole amplitude. We evaluated the one- and two-loop mass-renormalised Ward amplitudes numerically at the point $X_1$ of \cref{eq:points}: all the projections vanish, for each colour structure and for every coefficient of the expansion in~$\eps$ through $\mathcal{O}(\eps^0)$, within the numerical precision of the integrals, see \cref{tab:ward}.
\begin{table}[h]
	\centering
	\begin{tabular}{lccccc}
		\toprule
		& $\eps^{-4}$ & $\eps^{-3}$ & $\eps^{-2}$ & $\eps^{-1}$ & $\eps^{0}$ \\
		\midrule
		Absolute uncertainty   & $8\cdot10^{-34}$ & $9\cdot10^{-32}$ & $2\cdot10^{-30}$ & $7\cdot10^{-30}$ & $1\cdot10^{-29}$ \\
		Ward amplitude & $5\cdot10^{-51}$ & $1\cdot10^{-49}$ & $5\cdot10^{-49}$ & $1\cdot10^{-48}$ & $3\cdot10^{-48}$ \\
		\bottomrule
	\end{tabular}
	\caption{Two-loop Ward amplitudes at the point $X_1$ of \cref{eq:points}: largest absolute value, over the eight projections and the two colour structures, of the coefficient of each power of~$\eps$. We set $N_c = 3$ and $n_l = 5$.   The absolute uncertainty is estimated as the largest absolute difference between the Ward amplitudes computed with 30- and 40-digit target precision.}
	\label{tab:ward}
\end{table}

\paragraph{Bose symmetry.}
The amplitude is invariant under the simultaneous exchange of the momenta, polarisation vectors and colour indices of the two gluons.
This maps $\mathcal{C}_1 \leftrightarrow \mathcal{C}_2$ and changes the tensors as
\begin{equation}
	T_i \mapsto \eta_i \, T_i \,, \qquad
	\eta_i =
	\begin{cases}
		+1 & \text{if } i \in \{1, 2, 5, 6, 7, 8, 9, 10\} \,, \\
		-1 & \text{otherwise} \,.
	\end{cases}
\end{equation}
As a result, the coefficients of $\mathcal{C}_1$ and $\mathcal{C}_2$ in the bare form factors $F_{i}^{(\ell)}$, expanded as in \cref{eq:expansion}, are related by
\begin{equation}
	F_{2, i}^{(\ell)} \left(\vec{x}\right) = \eta_i \, F_{1, i}^{(\ell)} \left(\vec{x}' \right)\,,
	\label{eq:bose}
\end{equation}
where $\vec{x}'$ is obtained from $\vec{x}$ by swapping $p_1$ and $p_2$, namely
\begin{align}
	\vec{x}' = \left(s_{12}, s_{23}, s_{24}, s_{13}, s_{14}, s_{34}, m_t^2 \right) \,,
\end{align}
and the dependence on $\eps$ is suppressed.
Since the coefficients of $\mathcal{C}_1$ and $\mathcal{C}_2$ are computed independently from Feynman diagrams, rather than obtained one from the other, \cref{eq:bose} provides a non-trivial check of the entire workflow, from diagram generation to the evaluation of the loop integrals.
We evaluate the form factors at two points related by the swap $p_1 \leftrightarrow p_2$, running \textsc{AMFlow} separately for each of them.
We find agreement with \cref{eq:bose} through $\mathcal{O}(\eps^2)$ at one loop and through $\mathcal{O}(\eps^0)$ at two loops. The two-loop results are shown in \cref{tab:bose}.  More precisely, we define
\begin{align}
\Delta_{\textrm{Bose}}^{(\eps^j)} \equiv \max_{i=1,\ldots,16} \left| \frac{ F^{(2)}_{2, i, j}(\vec{x}) - \eta_i\, F^{(2)}_{1,i, j}(\vec{x}') }{ F^{(2)}_{2, i, j}(\vec{x})} \right|_{\vec{x}=X_1} \,,\label{eq:bosetest}
\end{align}
where $F^{(2)}_{k, i, j}$ is the contribution proportional of $\eps^j$ in the $i$-th bare form factor multiplying the colour structure $\mathcal{C}_k$.
\begin{table}[h]
	\centering
	\begin{tabular}{lccccc}
		\toprule
		& $\eps^{-4}$ & $\eps^{-3}$ & $\eps^{-2}$ & $\eps^{-1}$ & $\eps^{0}$ \\
		\midrule
		Uncertainty   & $2\cdot10^{-31}$ & $2\cdot10^{-30}$ & $8\cdot10^{-30}$ & $2\cdot10^{-30}$ & $2\cdot10^{-30}$ \\
		$\Delta_{\textrm{Bose}}^{(\eps^j)}$ & $3\cdot10^{-49}$ & $8\cdot10^{-49}$ & $2\cdot10^{-48}$ & $4\cdot10^{-50}$ & $9\cdot10^{-50}$ \\
		\bottomrule
	\end{tabular}
	\caption{Largest relative deviation from Bose symmetry $\Delta_{\textrm{Bose}}^{(\eps^j)}$ in \cref{eq:bosetest}, with 40-digit integrals. We set $N_c = 3$ and $n_l = 5$.  The uncertainty is the largest relative uncertainty for the specified $\epsilon$ coefficient of the bare form factors.}
	\label{tab:bose}
\end{table}

\subsection{Results}
\label{sec:results}

In this subsection, we present results at four points in the physical region for $t\bar{t}H$ production (see \cref{eq:physregion1,eq:physregion2}), given by the following values of the invariants $\vec x$:
\begin{equation}
	\begin{aligned}
		X_1 & = \left(1,-\frac{95}{291},-\frac{12}{281},-\frac{52}{187},-\frac{63}{146},\frac{77}{355},\frac{14}{457}\right) \,, \\
		X_2 & = \left(\frac{778}{21},-\frac{376063}{14448},-\frac{159}{25},-\frac{103}{16},-\frac{134237}{8925},\frac{7534897}{353073},1\right) \,, \\
		X_3 & = \left(\frac{509}{20},-\frac{15031}{1740},-\frac{271}{29},-\frac{172}{15},-\frac{97683}{13340},\frac{211363}{13340},1\right) \,, \\
		X_4 & = \left(\frac{1045}{49},-\frac{347092}{68355},-\frac{237}{22},-\frac{287}{45},-\frac{5063}{1078},\frac{353568}{34937},1\right)  \,.
	\end{aligned}
	\label{eq:points}
\end{equation}
The first point is taken from Ref.~\cite{Buccioni:2023okz}, rationalised to fewer digits to optimise the evaluation with \textsc{AMFlow}, while the other three are the benchmark points of Ref.~\cite{Agarwal:2024jyq}. 
We note that $X_1$ is given in units of $s_{12}$, and $X_2$, $X_3$ and $X_4$ are given in units of $m_t^2$. 
We set $\mu^2 = m_t^2$ at $X_1$ and $\mu^2 = s_{12}/4$ at $X_2$, $X_3$ and $X_4$.

From the finite remainders $\mathcal{F}^{(\ell)}$ of \cref{eq:Fexpansion}, we build the hard functions $\mathcal{H}$ by summing over the colours, polarisations and spins of all external particles,
\begin{align}
\label{eq:hardtree}
	\mathcal{H}^{(\ell)} & = \sum_{\mathrm{col}} \sum_{\mathrm{pol}} \left|\mathcal{F}^{(\ell)}\right|^2 \,, \\
\label{eq:hardloop}	
	\mathcal{H}^{(0\times\ell)} & = 2 \, \mathrm{Re} \sum_{\mathrm{col}} \sum_{\mathrm{pol}} \left(\mathcal{F}^{(0)}\right)^* \mathcal{F}^{(\ell)} \,.
\end{align}
The sum over colours is diagonal in the LCA,
\begin{equation}
	\sum_{\mathrm{col}} \mathcal{C}_k^* \, \mathcal{C}_l = \frac{N_c^3}{4} \, \delta_{kl} + \mathcal{O}(N_c)\,,
	\label{eq:coloursum}
\end{equation}
so that
\begin{align}
\label{eq:hardLCA}
	\mathcal{H}^{(\ell)} & = \frac{N_c^3}{4} \, \sum_{k = 1}^{2} \sum_{i,j = 1}^{16} \left(F_{{\rm fin}, k, i}^{(\ell)}\right)^* M_{ij} \, F_{{\rm fin}, k, j}^{(\ell)}\,, \\
\label{eq:hardLCAloop}
	\mathcal{H}^{(0\times\ell)} & = \frac{N_c^3}{2} \, \mathrm{Re} \sum_{k = 1}^{2} \sum_{i,j = 1}^{16} \left(F_{{\rm fin}, k, i}^{(0)}\right)^* M_{ij} \, F_{{\rm fin}, k, j}^{(\ell)}\,,	
\end{align}
where $M$ is defined in \cref{eq:Mmatrix}, $F_{{\rm fin},k,i}^{(\ell)}$ are the form factors of the finite remainders of \cref{eq:formfinite}, and $k$ labels the elements of the colour basis.
The values of the hard functions at the points in \cref{eq:points}, for $N_c = 3$ and $n_l = 5$, are given in \cref{tab:hard}.

The ancillary files contain the amplitude projections of \cref{eq:preformfactors} for every amplitude that appears on the right-hand sides of \cref{eq:Aren}, i.e.\ for $\mathcal{A}^{(0)}$, $\mathcal{A}^{(0)}_{\mathrm{mct},1}$, $\mathcal{A}^{(0)}_{\mathrm{mct},2}$, $\mathcal{A}^{(1)}$, $\mathcal{A}^{(1)}_{\mathrm{mct},1}$ and $\mathcal{A}^{(2)}$. They also include the matrix $M$ of \cref{eq:Mmatrix}, the definitions of the integral families and the list of two-loop master integrals, together with the numerical values of the bare form factors, of the form factors of the finite remainders and of the hard functions at the phase-space points $X_1$, $X_2$, $X_3$ and $X_4$ of \cref{eq:points}.

\begin{table}[h]
	\centering
	\begin{tabular}{@{}lcccc@{}}
		\toprule
		& $X_1$ & $X_2$ & $X_3$ & $X_4$ \\
		\midrule
		$\mathcal{H}^{(0)}$        & 199.224 & 116.748 & 71.1438 & 49.5732 \\
		$\mathcal{H}^{(0\times1)}$ & $-1107.05$ & 3946.81 & 2171.41 & 1327.28 \\
		$\mathcal{H}^{(1)}$        & 291667 & 57521.9 & 43425.1 & 25411.1 \\
		$\mathcal{H}^{(0\times2)}$ & $-302415$ & 1037.96 & $-28068.4$ & $-17238.6$ \\
		\bottomrule
	\end{tabular}
	\caption{Hard functions of \cref{eq:hardLCA,eq:hardLCAloop} at the points of \cref{eq:points}, for $N_c=3$ and $n_l=5$, with $\mu^2 = m_t^2$ at $X_1$ and $\mu^2 = s_{12}/4$ at $X_2$, $X_3$ and $X_4$.}
	\label{tab:hard}
\end{table}

\section{Conclusions}
\label{sec:conclusions}

In this work, we took a first step towards the two-loop QCD amplitudes for the production of a top--antitop pair in association with a Higgs boson in the gluon channel.
We worked in the leading-colour approximation and retained the exact dependence on the kinematic invariants and on the masses of the top quark and the Higgs boson.
We decomposed the amplitude into colour-stripped form factors, expressed them in terms of scalar integrals with exact rational coefficients, and evaluated the integrals numerically with \textsc{AMFlow} at several points in the physical region.
Our results pass a series of independent checks: the cancellation of UV and IR poles, gauge invariance, Bose symmetry, and agreement with the one-loop results of Ref.~\cite{Buccioni:2023okz}.
We provide benchmark values for the finite remainders and the hard functions, together with the expressions of the form factors in terms of scalar integrals, which can be used to reproduce our results as well as to facilitate and validate future calculations.

Beyond the benchmark values, our analysis provides information on the structure of the calculation.
By solving the IBP relations at fixed kinematics for all two-loop families simultaneously, we determined a basis of 674 master integrals and identified which families actually contribute to the amplitude.
In particular, the top sectors of all hexagon--triangle families are reducible and, once the mappings between families are taken into account, their master integrals are contained in the pentagon--box families, with the exception of 15 master integrals in families $F_9$ and $F_{10}$, all of which factorise into products of one-loop integrals.
This considerably restricts the set of integrals that must be computed, and can be exploited both in analytic and in numerical approaches to the reduction of the amplitude.
We also found that the maximal cuts of several box--triangle sectors of the pentagon--box families involve elliptic curves.
These sectors are the main obstacle to an analytic representation, and locating them is a prerequisite for any analytic approach.

Recent advances in machine-learning techniques~\cite{Breso-Pla:2024pda,Chen:2026bxb} show that high-multiplicity amplitudes can be interpolated from a relatively small number of phase-space points, with an accuracy sufficient for phenomenological studies.
In this light, the next steps towards phenomenological applications are a more efficient evaluation of the master integrals and an interpolation strategy, tailored to the intended studies, that minimises the number of evaluations of the two-loop hard functions.

\vspace{0.5cm}
\noindent {\bf Acknowledgments}\\
\noindent
We thank Xiang Chen and Massimiliano Grazzini for useful discussions and comments on the manuscript.
A.P.\ thanks the University of Zurich for its hospitality during the completion of this work. 
The work of A.P., M.B.\ and T.P.\ has been supported by the European Research Council under the European Union’s Horizon Europe research and innovation programme through grant No.~101040760 (ERC Starting Grant \textit{FFHiggsTop}).
Views and opinions expressed are however those of the author(s) only and do not necessarily reflect those of the European Union or the European Research Council Executive Agency. Neither the European Union nor the granting authority can be held responsible for them.
S.Z.~was supported by the Swiss National Science Foundation (SNSF) under the Ambizione grant No.~215960.
Large language models were used to help produce the TikZ code for the figures and to polish the text.
The authors take full responsibility for the content of this paper.

\section*{}
\label{sec:appendix}

\appendix
\section{Renormalisation constants and anomalous dimensions}
\label{app:constants}

The coefficients of the coupling renormalisation constant in \cref{eq:renormalisation,eq:Zexpansion} are
\begin{equation}
	\delta Z_{\alpha_s}^{(1)} = -\frac{\beta_0}{\epsilon} \,, \qquad \qquad
	\delta Z_{\alpha_s}^{(2)} = \frac{\beta_0^2}{\epsilon^2} - \frac{\beta_1}{2 \epsilon} \,,
	\label{eq:Zas}
\end{equation}
with
\begin{equation}
	\beta_0 = \frac{11}{3} C_A - \frac{4}{3} T_F n_l \,, \qquad \qquad
	\beta_1 = \frac{34}{3} C_A^2 - \frac{20}{3} C_A T_F n_l - 4 \, C_F T_F n_l \,.
	\label{eq:beta}
\end{equation}
We normalise the generators such that $T_F = 1/2$.
In the LCA, the Casimir eigenvalues are given by
\begin{align}
C_A = N_c \,, \qquad \qquad C_F = N_c/2 \,.
\end{align}
The on-shell renormalisation constants of the top-quark mass and field are~\cite{Melnikov:2000zc}
\begin{align}
	\delta Z_m^{(1)} & = - C_F \left(\frac{3}{\epsilon} + \frac{4}{1-2 \epsilon} \right) \left(\frac{\mu^2}{m_t^2} \right)^{\!\epsilon} e^{\epsilon \gamma_E} \Gamma(1 + \epsilon) \,, \label{eq:Z1OS} \displaybreak[0] \\
	\delta Z_m^{(2)} & = \delta Z_{\alpha_s}^{(1)} \delta Z_m^{(1)} + \left(\frac{\mu^2}{m_t^2} \right)^{\!2\epsilon} e^{2 \epsilon \gamma_E} \Gamma(1 + \epsilon)^2 C_F \notag \\
	& \phantom{=} \ \Big[ C_F \Big(\frac{9}{2\epsilon^2} + \frac{45}{4\epsilon} + \frac{199}{8} - 30 \zeta_2 + 48 \zeta_2 \log2 - 12 \zeta_3 \Big) \notag \\
	& \phantom{=} \  + C_A \Big(- \frac{11}{2\epsilon^2} - \frac{91}{4 \epsilon} - \frac{605}{8} + 8 \zeta_2 - 24 \zeta_2 \log 2 + 6 \zeta_3 \Big) \notag \\
	& \phantom{=} \  + T_F n_l \Big(\frac{2}{\epsilon^2} + \frac{7}{\epsilon} + \frac{45}{2} + 8 \zeta_2 \Big)\Big] + \mathcal{O}(\epsilon) \,, \label{eq:Zm2} \displaybreak[0] \\
	\delta Z_t^{(1)} & = \delta Z_m^{(1)} \,, \displaybreak[0] \\
	\delta Z_t^{(2)} & = \delta Z_{\alpha_s}^{(1)} \delta Z_t^{(1)} + \left(\frac{\mu^2}{m_t^2} \right)^{\!2 \epsilon} e^{2 \epsilon \gamma_E} \Gamma(1 + \epsilon)^2 C_F \notag \\
	& \phantom{=} \   \Big[ C_F \Big(\frac{9}{2\epsilon^2} + \frac{51}{4\epsilon} + \frac{433}{8} - 78 \zeta_2 + 96 \zeta_2 \log 2 - 24 \zeta_3 \Big) \notag \\
	& \phantom{=} \   + C_A \Big(- \frac{11}{2\epsilon^2} - \frac{101}{4\epsilon} - \frac{803}{8} + 30 \zeta_2 - 48 \zeta_2 \log 2 + 12 \zeta_3 \Big) \notag \\
	& \phantom{=} \   + T_F n_l \Big(\frac{2}{\epsilon^2} + \frac{9}{\epsilon} + \frac{59}{2} + 8 \zeta_2 \Big)\Big] + \mathcal{O}(\epsilon) \,. \label{eq:Zt2}
\end{align}
In \cref{eq:Zm2,eq:Zt2}, we omitted the contributions of closed top-quark loops, which are subleading in colour. 
We note that the first term in each of \cref{eq:Zm2,eq:Zt2} originates from the renormalisation of the strong coupling, and that the $\log 2$ terms cancel in the LCA.

The cusp anomalous dimension and the anomalous dimensions of the gluon and of the heavy quark entering \cref{eq:GammaLC} are given by~\cite{Becher:2009qa,Becher:2009kw}
\begin{align}
	\gamma_{\mathrm{cusp}}^{(1)} & = 4 \,, &
	\gamma_{\mathrm{cusp}}^{(2)} & = \left(\frac{268}{9} - 8 \zeta_2 \right) C_A - \frac{80}{9} T_F n_l \,, \label{eq:gcusp} \\
	\gamma_g^{(1)} & = - \beta_0 \,, &
	\gamma_g^{(2)} & = C_A^2 \left( - \frac{692}{27} + \frac{11}{3} \zeta_2 + 2 \zeta_3 \right) + C_A T_F n_l \left(\frac{256}{27} - \frac{4}{3} \zeta_2 \right) + 4 C_F T_F n_l \,, \label{eq:gg} \\
	\gamma_Q^{(1)} & = - 2 C_F \,, &
	\gamma_Q^{(2)} & = C_F C_A \left(4 \zeta_2 - \frac{98}{9} - 4 \zeta_3 \right) + \frac{40}{9} C_F T_F n_l \,. \label{eq:gQ}
\end{align}

\section{Tensor basis elements}
\label{app:tensor}

The tensors $T_i$ used to decompose the amplitude in \cref{eq:tensordec} are given by
\begin{equation}
	\begin{aligned}
		T_1 & = m_t \gA \bar v(p_4) (\slashed p_1 - \slashed p_2) u(p_3) \,, \\
		T_2 & = \gA \bar v(p_4) (\slashed p_1 \slashed p_2 - \slashed p_2 \slashed p_1) u(p_3) \,, \\
		T_3 & = m_t^2 \gA \bar v(p_4) u(p_3) \,, \\
		T_4 & = m_t \gA \bar v(p_4) (\slashed p_1 + \slashed p_2) u(p_3) \,, \\
		T_5 & = m_t^2 \gS \bar v(p_4) u(p_3) \,, \\
		T_6 & = m_t \, (\ep13)  (\ep23) \bar v(p_4) (\slashed p_1 + \slashed p_2) u(p_3) \,, \\
		T_7 & = m_t \, (\ep14)  (\ep24) \bar v(p_4) (\slashed p_1 + \slashed p_2) u(p_3) \,, \\
		T_8 & = m_t \gS \bar v(p_4) (\slashed p_1 + \slashed p_2) u(p_3) \,, \\
		T_9 & = s_{12} \, (\ep13) (\ep23) \bar v(p_4) u(p_3) \,, \\
		T_{10} & = s_{12} \, (\ep14) (\ep24) \bar v(p_4) u(p_3) \,, \\
		T_{11} & = m_t \, (\ep13) (\ep23) \bar v(p_4) (\slashed p_1 - \slashed p_2) u(p_3) \,, \\
		T_{12} & = m_t \, (\ep14) (\ep24) \bar v(p_4) (\slashed p_1 - \slashed p_2) u(p_3) \,, \\
		T_{13} & = m_t \gS \bar v(p_4) (\slashed p_1 - \slashed p_2) u(p_3) \,, \\
		T_{14} & = (\ep13) (\ep23) \bar v(p_4) (\slashed p_1 \slashed p_2 - \slashed p_2 \slashed p_1) u(p_3) \,, \\
		T_{15} & = (\ep14) (\ep24) \bar v(p_4) (\slashed p_1 \slashed p_2 - \slashed p_2 \slashed p_1) u(p_3) \,, \\
		T_{16} & = \gS \bar v(p_4) (\slashed p_1 \slashed p_2 - \slashed p_2 \slashed p_1) u(p_3) \,. \\
	\end{aligned}
	\label{eq:tensors}
\end{equation}
The overall factors of $m_t$ and $s_{12}$ ensure that all tensors have the same mass dimension.
We refer to Ref.~\cite{Buccioni:2023okz} for a thorough discussion of their derivation.

\newpage

\bibliography{bibliography}

\end{document}